\documentclass[11pt,a4paper]{article}
\usepackage[T1]{fontenc}
\usepackage[utf8]{inputenc}
\usepackage{lmodern}
\usepackage[margin=1in]{geometry}
\usepackage{amsmath,amssymb,amsthm}
\usepackage{graphicx}
\usepackage{booktabs}
\usepackage{xcolor}
\usepackage{tikz}
\usepackage{subfigure}
\usepackage{enumitem}
\usepackage[colorlinks=true,linkcolor=black,citecolor=black,urlcolor=black]{hyperref}

\newtheorem{theorem}{Theorem}
\newtheorem{lemma}{Lemma}
\newtheorem{example}{Example}
\theoremstyle{remark}

\definecolor{cgreen}{HTML}{6B8A6A}
\definecolor{cpurple}{HTML}{8A668A}
\definecolor{corange}{HTML}{C08A4E}
\definecolor{cblue}{HTML}{3D607E}
\definecolor{cgood}{HTML}{4E8A4E}
\definecolor{cbad}{HTML}{C0392B}

\newcommand{\J}{\mathcal{J}}
\newcommand{\D}{\mathcal{D}}
\newcommand{\OPT}{\mathrm{OPT}}
\newcommand{\zLP}{z^{\mathrm{LP}}}

\usepackage{todonotes}
\setuptodonotes{inline,backgroundcolor=cblue!10,bordercolor=cblue,size=\small}

\newcommand{\gref}[1]{(\ref{#1}$_\delta$)}

\title{Approximating Fair Repetitive Scheduling\\ on Heterogeneous Machines\thanks{An extended abstract of this paper appears in the Proceedings of the AAAI Conference on Artificial Intelligence (AAAI 2027).}}
\author{
    Moritz Buchem\thanks{Faculty of Mathematics and Computer Science, University of Bremen, Germany.\newline \texttt{\{mbuchem,nicole.megow\}@uni-bremen.de}}
    \and
    Nicole Megow\footnotemark[2]
    \and
    Marc Uetz\thanks{Department of Applied Mathematics, University of Twente, The Netherlands. \texttt{m.uetz@utwente.nl}}
    \and
    Leoni Winschermann\thanks{Department of Wind and Energy Systems, Technical University of Denmark, Denmark. \texttt{lewin@dtu.dk}}
}
\date{}

\begin{document}

\maketitle

\begin{abstract}
We study a scheduling problem over time in which a recurring set of agents competes for processing resources across multiple periods, such as days. In each period, every agent submits one job, and the task is to compute one schedule per period in order to achieve fairness over the full planning horizon. For each agent, we sum its weighted completion times over all periods. We seek a sequence of schedules that minimizes the maximum of these sums over all agents. Our main results concern this problem, which we call fair repetitive scheduling, in the general setting of unrelated parallel machines. For this model, we obtain the first approximation algorithm when jobs are allowed to be preempted. In the non-preemptive setting, we present approximation algorithms for identical machines and the single-machine setting. Beyond this, we study the agent-invariant setting in which neither processing times nor weights depend on the agent, that is, on any given day all agents submit a job of the same size and weight. For that special case, we show that we can even approximate the optimal solution arbitrarily well in time polynomial in the number of agents, days and machines, if all jobs are released at the same time.
\end{abstract}

\section{Introduction}
Scheduling problems traditionally focus on finding a schedule for a single planning period that optimizes overall efficiency such as the makespan, from the perspective of the machines, or the total weighted completion time, from the perspective of the jobs. However, as pointed out in a recent position paper by Lackner~\cite{lackner2025schedules},
in many real-world applications, such as workforce scheduling, cloud computing, or service systems, the same agents recur across multiple periods with repeating processing requirements, often with varying characteristics. In such settings, a schedule that appears optimal on any single day may repeatedly disadvantage the same agent, as the following example illustrates.

\begin{example}
Every morning Alice, Bob and Carol arrive at a university coffee spot at the same time, and each orders exactly one coffee. The barista prepares one coffee at a time, so the order of preparation
must be decided each day, and the time a drink takes depends on what was ordered. Consider a three-day period with the following preparation times.
\begin{itemize}
    \item Day 1: $p_{\mathrm{Alice},1} = 2$, $p_{\mathrm{Bob},1} = 3$,
          $p_{\mathrm{Carol},1} = 4$
    \item Day 2: $p_{\mathrm{Alice},2} = 5$, $p_{\mathrm{Bob},2} = 3$,
          $p_{\mathrm{Carol},2} = 1$
    \item Day 3: $p_{\mathrm{Alice},3} = 2$, $p_{\mathrm{Bob},3} = 3$,
          $p_{\mathrm{Carol},3} = 4$
\end{itemize}
Focusing on the single day efficiency means serving in shortest-processing-time-first (SPT) order. Although the three place identical total demands on the barista,
this leaves Carol with a total completion time of $19$ time units, summed over the three days, against $13$ for Alice and
$14$ for Bob. Taking a more global perspective and balancing the days against one another, one could consider the following schedule: Bob, Alice, Carol on Day~1; Carol, Bob, Alice on Day~2;
Alice, Carol, Bob on Day~3. In this schedule, each of them has a total completion time of $16$ time units over all three days.
\end{example}
The example illustrates that in order to achieve fairness across a longer planning horizon one must give up on efficiency for each day. Such scenarios naturally lead to the question of how to compute schedules that ensure a ``globally fair'' allocation of resources across longer planning horizons. Despite the plethora of research on scheduling, fair resource allocation and fair division, fairness in repetitive scheduling environments remains underrepresented and has only recently begun to receive attention. Heeger et al.~\cite{HeegerHMMNS21} and Hermelin et al.~\cite{2025HermelinFairnessinRepetitiveScheduling} introduced the model of {\em fair repetitive scheduling} capturing fairness among agents who repeatedly share processing resources over multiple days or periods.  We describe the model below, generalizing the originally presented model to settings with multiple machines.

\subsection{Fair repetitive scheduling}
We study a repetitive scheduling problem over a finite set of days $\mathcal{D}=\{1,\dots,D\}$ and a fixed set of agents $\mathcal{J}=\{1,\dots,n\}$. On each day $d\in\mathcal{D}$, every agent $j\in\mathcal{J}$ submits one job, and the set of jobs must be processed in a machine environment $\mathcal{M}_d$, which may even vary from day to day. If the job of agent $j$ is processed on machine $i\in\mathcal{M}_d$ on day $d$, then its processing time is $p_{jdi}$, its \emph{release time} is $r_{jd}\geq 0$, measured from the start of day~$d$, and its weight is $w_{jd}\geq 0$.

A feasible schedule for day $d$ assigns each agent's job to a machine $\sigma_d(j)\in\mathcal{M}_d$ and specifies its execution time on that machine. We consider both the non-preemptive and the preemptive setting. In the non-preemptive setting, each job must be processed in one contiguous time interval within the day and a schedule can be given by a processing order for each machine, whereas in the preemptive setting a job may be interrupted and resumed later on any of the machines such that none of its processing intervals overlap. For each job all of its processing intervals must be determined such that no two jobs are processed at the same time on the same machine. Let $C_{jd}$ denote the completion time of agent $j$'s job on day $d$. The cumulative weighted completion time of agent $j$ over the planning horizon is defined as $C_j := \sum_{d \in \mathcal{D}} w_{jd}C_{jd}$. The objective is to minimize the maximum cumulative weighted completion time over all agents, that is,
\[
\min \max_{j\in \mathcal{J}} C_j.
\]
In other words, the completion times are summed over the days and the maximum is taken over the agents. We refer to this most general problem variant as fair repetitive scheduling with release times on unrelated machines. Special cases include the single machine environment, identical parallel machines with $p_{jdi}=p_{jd}$ and related machines, where each machine $i$ has an associated speed $s_i$ and $p_{jdi}=p_{jd}/s_{i}$.

\paragraph{On the choice of the fairness measure.} Note that completion times are measured from the start of each day. Thus, $C_{jd}$ includes the time before the release of a job. With this choice, we extend the completion-time model studied by Hermelin et al.~\cite{2025HermelinFairnessinRepetitiveScheduling,hermelin2025approximationalgorithmsfairrepetitive} and Plotkin et al.~\cite{plotkin2026} to heterogeneous machines, weights and release times. An alternative measure is the \emph{flow time} $F_{jd}=C_{jd}-r_{jd}$, which measures the time from release to completion. If all jobs are released at time~$0$, completion time and flow time coincide. We come back to the difference between the two measures in Section~\ref{sec:discussion}.

A {\em $\rho$-approximation} algorithm for our problem is an algorithm that runs in time polynomial in the input and is guaranteed to find, for any input instance, a schedule with objective value at most $\rho$ times the optimal objective value. A family of algorithms that gives a $(1+\epsilon)$-approximation algorithm for any constant $\epsilon>0$ is called a {\em polynomial-time approximation scheme (PTAS)}.

\subsection{Previous work}
Previous work on the repetitive scheduling problem with the above fairness objective focused on its computational complexity~\cite{2025HermelinFairnessinRepetitiveScheduling} as well as practical results~\cite{plotkin2026} in a single machine environment without weights and release times.
Hermelin et al.~\cite{2025HermelinFairnessinRepetitiveScheduling} proved that the problem is strongly NP-hard, even without weights, and that it does not admit a better than $38/37$-approximation algorithm, unless P=NP. It remains weakly NP-hard even for $D\geq 4$ days. They complement these results with a polynomial-time algorithm for $D=2$, and also give parameterized complexity results. Moreover, they show that the ``price of fairness'', a general notion for quantifying the global loss of utility when enforcing a fair solution~\cite{2011BertsimasPriceOfFairness}, can be unbounded in general. The remaining case $D=3$ was recently shown to be weakly NP-hard as well~\cite{KorenPS26}.
Further, Plotkin et al.~\cite{plotkin2026} present a polynomial-time algorithm for unit jobs, i.e., $p_{jd} = 1$ for all $d \in \mathcal{D}$ and $j \in \mathcal{J}$, and perform an experimental study for a MILP formulation and greedy heuristics.

Also other, due date related objectives have been considered for repetitive scheduling on a single machine, with fairness defined as a minimal number of days on which a job is scheduled before its due date, or scheduled at all. The results are computational complexity as well as fixed parameter tractability~\cite{HeegerHMMNS21,HeegerEtAL2025IntervalRepetitiveScheduling}.

Recently, Hermelin et al.~\cite{hermelin2025approximationalgorithmsfairrepetitive} presented the first approximation algorithms for our fairness criterion of cumulative completion times on a single machine with unit weights: For the general setting in which each agent may submit a job of arbitrary processing time each day, they present a $2$-approximation based on a linear programming (LP) relaxation using daily completion times as decision variables and a PTAS for a constant number of days.
Further, they consider the day-invariant model in which agent $j$ presents the same job every day, i.e., $p_{jd} = p_j$ for every $d \in \mathcal{D}$, and  present a $(({1+\sqrt2})/{2}+\epsilon)$-approximation and a quasi-polynomial-time approximation scheme (QPTAS).

Other, more distantly related work includes an early introduction of repetitive scheduling in the context of car sharing~\cite{DBLP:journals/jal/AjtaiANRSW98,DBLP:journals/jal/Naor05}.
Fairness over repeated rounds has also been studied in fair division. Igarashi et al.~\cite{IgarashiLNN24} consider the repeated allocation of indivisible items and ask for sequences of allocations that satisfy fairness notions such as envy-freeness over all rounds. Fair scheduling within a single period is studied by Li et al.~\cite{LiLZ21}, who allocate interval jobs with release times and deadlines to agents under maximin share fairness and envy-freeness. Both lines of work consider fairness notions and feasibility constraints that are different from ours, and neither of them covers our objective.

\subsection{Our contribution}

All previous approximation results are restricted to a single machine with unit weights and no release times~\cite{hermelin2025approximationalgorithmsfairrepetitive}. We present the first results for fair repetitive scheduling on multiple machines, even in the very general unrelated parallel machine environment, and additionally handle weights and release times. Table~\ref{tab:results} gives an overview of our results.

\begin{table}[t]
\centering
\small
\begin{tabular}{@{}lccclll@{}}
\toprule
machines & pmtn & $w_{jd}$ & $r_{jd}$ & previous & this paper & \\
\midrule
single    & --         & --         & --         & $2$ \cite{hermelin2025approximationalgorithmsfairrepetitive} & $2+\epsilon$ & (Theorem~\ref{thm:single}) \\
single    & --         & \checkmark & --         & --  & $2+\epsilon$ & (Theorem~\ref{thm:single}) \\
single    & --         & \checkmark & \checkmark & --  & $3+\epsilon$ & (Theorem~\ref{thm:single}) \\
identical & --         & \checkmark & --         & --  & $4+\epsilon$ & (Theorem~\ref{thm:ident-np}) \\
identical & --         & \checkmark & \checkmark & --  & $3+2\sqrt{2}+\epsilon$ & (Theorem~\ref{thm:ident-np}) \\
unrelated & \checkmark & \checkmark & \checkmark & --  & $4+\epsilon$ & (Theorem~\ref{thm:unr-p}) \\
\midrule
unrelated, agent-invariant & -- & $w_d$ & -- & NP-hard \cite{2025HermelinFairnessinRepetitiveScheduling} & $1+\epsilon$ & (Theorem~\ref{thm:jobinvptas-unr}) \\
\bottomrule
\end{tabular}
\caption{Overview of approximation factors for fair repetitive scheduling. A check mark indicates that preemption (pmtn), weights $w_{jd}$ or release times $r_{jd}$ are part of the model. The lower bound of $38/37$~\cite{2025HermelinFairnessinRepetitiveScheduling} applies to all rows but the last. In the last row, the problem is NP-hard already on a single machine, and the factor $1+\epsilon$ requires that the agents are listed explicitly.}
\label{tab:results}
\end{table}

We first focus on the {\em agent-invariant setting}, in which no
parameter depends on the agent: on any given day, all agents submit the same job, so that $p_{jdi} = p_{di}$ and $w_{jd} = w_{d}$ for all $j \in \mathcal{J}$. Furthermore, we assume that all jobs are released at time~$0$ on each day.
Although this is arguably a most basic variant of the model, it was recently shown to be NP-hard even on a single machine~\cite{2025HermelinFairnessinRepetitiveScheduling}.
Our first main result is:
\begin{enumerate}
    \item {\interlinepenalty=10000 A non-preemptive $(1+\epsilon)$-approximation algorithm in the agent-invariant setting on heterogeneous machines with running time polynomial in the numbers of agents, days and machines for any $\epsilon>0$ (Theorem~\ref{thm:jobinvptas-unr}). This is a PTAS if the agents are listed explicitly or $n$ is encoded in unary. Under a compact binary encoding of $n$, the running time is pseudo-polynomial.\par}
\end{enumerate}

To obtain this algorithm, we give a non-trivial reduction to the problem of makespan minimization on identical parallel machines with bag constraints, introduced by Das and Wiese~\cite{2017DasWieseMinMakespanBagConstraints}. Here, jobs are partitioned into bags and each machine is only allowed to process one job per bag; details will be given later. (Efficient) polynomial-time approximation schemes have been presented by Das and Wiese~\cite{2017DasWieseMinMakespanBagConstraints} and Grage et al.~\cite{grage2019eptas}. Our key structural insight (Lemma~\ref{lem:cmaxoptscheds}) is that there exists a class of optimal schedules that uses makespan-optimal schedules for each individual day.

We then consider the general setting and show the power of a time-indexed linear programming relaxation in designing approximation algorithms for the most general multi-machine setting. To this end, we consider an LP relaxation that has been introduced by Dyer and Wolsey~\cite{dyer1990formulating} for minimizing the sum of weighted completion times on a single machine and became a prominent tool for algorithm design and performance analysis in a variety of different machine and job environments. We show how to extend it to fair repetitive scheduling and how to utilize different established rounding strategies such as slow-motion~\cite{SchulzS97} and $\alpha$-point scheduling~\cite{2006SkutellaListSchedAlphaPoints} to obtain the following results:
\begin{enumerate}
\setcounter{enumi}{1}
\item a preemptive $(4+\epsilon)$-approximation on unrelated machines with release times (Theorem \ref{thm:unr-p});
\item a non-preemptive $(4+\epsilon)$-approximation on identical parallel machines without release times, and a $(5.83+\epsilon)$-approximation with release times (Theorem \ref{thm:ident-np});
    \item a non-preemptive $(2+\epsilon)$-approximation on a single machine without release times, and a $(3+\epsilon)$-approximation with release times (Theorem \ref{thm:single});
\item a matching lower bound of $2$ on the integrality gap of the time-indexed relaxation on a single machine, already for two days (Theorem~\ref{thm:int-gap}).
\end{enumerate}
Moreover, we show that our result for preemptive scheduling on unrelated machines extends to the more general polytope scheduling problem (Theorem~\ref{thm:psp}).

\paragraph{Lower bounds.} The hardness of approximation within $38/37$ by Hermelin et al.~\cite{2025HermelinFairnessinRepetitiveScheduling} for the general problem on a single machine carries over to all our general multi-machine models, as they include this case. The integrality gap in Theorem~\ref{thm:int-gap}, in contrast, is a limitation of the LP and not of the problem. We discuss in Section~\ref{sec:discussion} what these bounds imply for the tightness of our results.

\section{The agent-invariant setting}
\label{sec:job-inv}

In this section, we focus on the agent-invariant setting which, somewhat surprisingly, is already NP-hard~\cite{2025HermelinFairnessinRepetitiveScheduling}. We present a non-preemptive $(1+\epsilon)$-approximation algorithm, even on heterogeneous machines, with running time polynomial in $n$, $D$ and the number of machines. Some care is needed regarding the encoding of the input. An agent-invariant instance can be encoded compactly by the numbers $p_{di}$ and $w_d$ and a binary encoding of the number of agents~$n$. Our running time is polynomial in the input size under an \emph{explicit encoding}, i.e., if the agents are listed explicitly or $n$ is encoded in unary, and it is pseudo-polynomial under the compact binary encoding of $n$. However, any algorithm that outputs a schedule will have output-complexity polynomial in $n$. Throughout this section, we assume that all processing times are positive. Otherwise, all jobs of a day can be completed at time~$0$ on a machine with processing time~$0$.

\begin{figure}[b]
    \centering
    \subfigure[Schedule for fair repetitive scheduling problem depicted as an assignment of jobs to time slots.]{
        \includegraphics[page = 1,width = 0.47\textwidth]{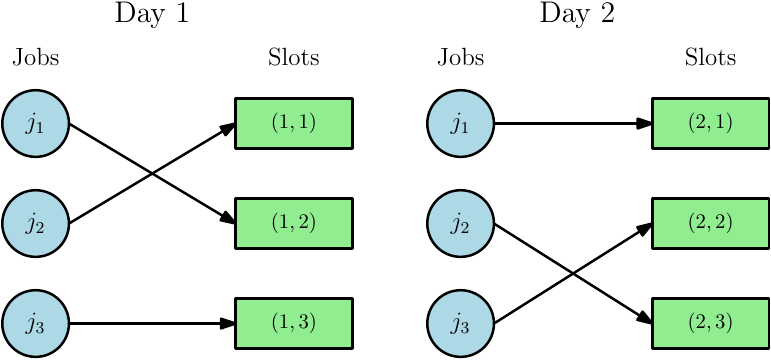}
        \label{fig:vis-fairrepinst}
    }
    \hfill
    \subfigure[Schedule for makespan minimization with bag constraints depicted as an assignment of time slots (translated into jobs) to agents (translated into machines).]{
        \includegraphics[page=2,width = 0.47\textwidth]{Figures/fairrepschedfigures2.pdf}
        \label{fig:vis-bagschedinst}
    }
    \caption{Visualization of the reduction underlying the proof of Theorem~\ref{thm:jobinvptas} for a small instance with $2$ days and $3$ agents.}
    \label{fig:visualization-jobinvredsingle}
\end{figure}

The result is based on a reduction to the problem \emph{makespan minimization with bag constraints} introduced by Das and Wiese~\cite{2017DasWieseMinMakespanBagConstraints}.
In this problem, we are given a set of $m$ identical parallel machines and a set of jobs $\mathcal{Q}$  where job~$j$ has processing time $p_j$. Furthermore, $\mathcal{Q}$ is partitioned into~$b$ bags $B_1,\dots,B_b$. A feasible schedule $\sigma$ is an assignment of jobs to machines such that no two jobs from the same bag are assigned to the same machine. We denote by $C_i := \sum_{j \in \mathcal{Q}: \sigma(j) = i} p_j$ the load of machine $i$. The goal is to minimize the maximum machine load which is also referred to as the makespan.

An important observation is that when processing times are uniform within a day, the order does not change the completion times. Therefore, one can interpret our problem of fair repetitive scheduling as an assignment problem between jobs and time slots with the additional constraint that each job needs to be assigned to exactly one time slot per day and no two jobs may be assigned to the same time slot. The idea of the reduction is to give agents the role of machines and time slots the role of jobs and define a bag for each day which contains all time slots of this day. A visualization of the reduction is shown for a small example in Figure~\ref{fig:visualization-jobinvredsingle}.

\begin{theorem}
\label{thm:jobinvptas}
For any $\epsilon > 0$, fair repetitive scheduling without release times in the agent-invariant setting on a single machine admits a $(1+\epsilon)$-approximation algorithm with running time polynomial in $n$ and $D$, i.e., a PTAS under explicit encoding of the agents.
\end{theorem}

\begin{proof}
    Let $\mathcal{I}$ be an instance of fair repetitive scheduling in the agent-invariant setting on a single machine with parameters $p_{d}$ and $w_d$ for all $d \in \mathcal{D}$. We now construct an instance $\mathcal{I'}$ of makespan minimization with bag constraints. To do this we need to define the set of machines, the set of jobs with their processing times and the bags:
    \begin{itemize}
        \item For each agent $j$ of instance $\mathcal{I}$, we define a machine $m^j$ in instance $\mathcal{I'}$.
        \item For every day $d \in \mathcal{D}$ and $t\in \{1,\dots,n\}$ we define a job $(d,t)$ with processing time $q_{dt} = t\cdot p_dw_d$. The job $(d,t)$ corresponds to the $t$-th time slot on day $d$ and its processing time is the weighted completion time of any job $j$ of instance $\mathcal{I}$ being scheduled in that time slot.
        \item Finally, the bags are defined based on the days, i.e., for each day $d \in \mathcal{D}$ we have a bag $B_d = \{(d,t)\mid t=1,\dots,n\}$.
    \end{itemize}
    Observe that instance $\mathcal{I'}$ consists of $n$ machines, $nD$ many jobs and $D$ many bags.

    Next, we show that any solution for fair repetitive scheduling on instance $\mathcal{I}$ can be translated into a solution of makespan minimization with bag constraints on instance $\mathcal{I'}$ while maintaining the same objective value and vice versa. To this end, let $\sigma$ be a feasible schedule for instance $\mathcal{I}$ with $\sigma_d(j,t) = 1$ if the job of agent $j$ is scheduled in the $t$-th time slot on day~$d$ and $\sigma_d(j,t) = 0$ otherwise. The objective value of the schedule based on $\sigma$ is
    \[
    \max_{j = 1,\dots,n} \sum_{d \in \mathcal{D}}\sum_{t=1}^{n} \sigma_d(j,t)tp_dw_d.
    \]
    Observe that by reinterpreting $\sigma$, it also gives a feasible schedule for instance $\mathcal{I'}$ with $\sigma_d(j,t) = 1$ iff job $(d,t)$ is assigned to machine $m^j$. The objective of this schedule is the maximum load over all machines which is again
    \[
    \max_{j = 1,\dots,n} \sum_{d \in \mathcal{D}}\sum_{t=1}^n \sigma_d(j,t)tp_dw_d.
    \]
    A similar translation can be formulated for the other direction: as each bag contains $n$ jobs and there are $n$ machines, every feasible schedule for $\mathcal{I'}$ assigns exactly one job per bag to every machine, i.e., exactly one time slot per day to every agent. This shows that the two problems are equivalent and any $\rho$-approximation for $\mathcal{I'}$ also computes a $\rho$-approximate solution for $\mathcal{I}$. Therefore, the (E)PTAS introduced for makespan minimization with bag constraints by Das and Wiese~\cite{2017DasWieseMinMakespanBagConstraints} or Grage et al.~\cite{grage2019eptas} can be used to obtain a $(1+\epsilon)$-approximation algorithm for fair repetitive scheduling on a single machine in the agent-invariant setting.
\end{proof}

We now extend the reduction to the unrelated machines setting. Recall that in the agent-invariant setting, the processing times solely depend on the day and machine, i.e., $p_{jdi} = p_{di}$. The key ingredient of the extension is that we can restrict ourselves to a {\em structured set} of schedules which can be constructed by a greedy algorithm. To this end, fix a day $d$ and observe that, since all jobs on day $d$ are identical and available at time $0$, a machine that processes $k$ jobs without idle time completes them at times $p_{di}, 2p_{di}, \dots, k\,p_{di}$. This motivates defining the multiset of \emph{relevant slots} on day $d$ as
\begin{equation*}
    S_d \ := \ \{\, t \cdot p_{di} \ : \ i \in \mathcal{M}_d,\
    t \in \{1,\dots,n\} \,\},
\end{equation*}
and we write $s^d_1 \leq s^d_2 \leq \dots$ for its elements in
non-decreasing order, breaking ties by machine index. A schedule without idle time
for day $d$ amounts to a choice of $n$ slots from $S_d$, one per
agent, that forms a prefix $p_{di},2p_{di},\dots,k_i\,p_{di}$ of the slots of every machine~$i$, where $k_i$ is the number of jobs assigned to machine~$i$. We call a schedule for day~$d$ \emph{$C_{\max}$-optimal} if
it uses the $n$ smallest slots $s^d_1, \dots, s^d_n$.
These slots are indeed feasible: as the slots of a machine are increasing in $t$, every slot of machine $i$ that precedes one of the $n$ smallest slots is itself among the $n$ smallest slots. Hence, the $n$ smallest slots form a prefix on every machine. Writing $n^d_i$ for the number of slots selected on machine $i$,
such a schedule assigns $n^d_i$ jobs to machine $i$ and indeed
minimizes the makespan $\max_k s^d_k$ on day $d$. The $n$ smallest
slots can be computed in time $O(nm)$, where $m:=|\mathcal{M}_d|$ denotes the number of machines.

In the following lemma, we show that we may restrict ourselves to $C_{\max}$-optimal schedules. The proof rests on the observation that these schedules do not only dominate other schedules in terms of their makespan but in each of their $k \leq n$ smallest completion times. To this end, we first normalize an optimal schedule such that it has no idle time, which is possible since all jobs are released at time~$0$. Then, the completion times on day $d$ are slots of $S_d$, and we can move every job that is not scheduled in one of the $n$ smallest slots to a free slot among them without delaying it.

 \begin{lemma}
 \label{lem:cmaxoptscheds}
     Let $\mathcal{I}$ be an instance of fair repetitive scheduling without release times on (un)related parallel machines in the agent-invariant setting. Then there exists an optimal schedule $\sigma^*$ that is a $C_{\max}$-optimal schedule on each day $d$.
 \end{lemma}

\begin{proof}
    Since all jobs are released at time~$0$, we can process the jobs assigned to a machine consecutively from time $0$ on, in the same order, without delaying any job. Hence, we may restrict ourselves to schedules without idle time.
    For the sake of contradiction, let $\sigma$ be an optimal schedule for our fair repetitive scheduling instance that maximizes the number of days on which $\sigma$ is $C_{\max}$-optimal. Let $d \in \mathcal{D}$ be such that $\sigma$ is not $C_{\max}$-optimal for~$d$. Let $t_1(\sigma_d) \leq t_2(\sigma_d)\leq \dots \leq t_n(\sigma_d)$ be the completion times of jobs in $\sigma$ for~$d$. We know that $t_k(\sigma_d) \in S_d$ for every $1\leq k\leq n$.

    We construct $\sigma^*$ by using the schedule~$\sigma$ for every day except $d$ and replace the schedule on day $d$ with a $C_{\max}$-optimal schedule $\sigma^*_d$. Since $\sigma^*_d$ is $C_{\max}$-optimal it uses the first $n$ slots in $S_d$. Let $j_k$ be the job with the smallest completion time in $\sigma_d$ that is not among the first $n$ slots in $S_d$ and assign it to the first free slot among these. This does not increase the completion time of $j_k$ and, therefore, does not affect the maximum cumulative completion time of the schedule. Repeating this for all jobs that are assigned to slots other than the first $n$ in $S_d$ yields a $C_{\max}$-optimal schedule for day $d$.  Thus, we have increased the number of days on which the schedule is $C_{\max}$-optimal; a contradiction.
\end{proof}

This structural property has two implications: (1) for every day the number of slots used per machine can be precomputed and (2) the remaining problem is again to find an assignment of jobs to slots which allows us to generalize the reduction from a single machine to (un)related parallel machines. More precisely, we map slot $s^d_k$ to a job of size $w_d s^d_k$, agents to identical machines and days to bags. The bags enforce one slot per agent per day, and the maximum machine load equals the fairness objective.
\begin{theorem}
\label{thm:jobinvptas-unr}
For any $\epsilon > 0$, fair repetitive scheduling without release times in the agent-invariant setting on unrelated machines admits a $(1+\epsilon)$-approximation algorithm with running time polynomial in $n$, $D$ and the number of machines, i.e., a PTAS under explicit encoding of the agents.
\end{theorem}

\begin{proof}
 Let $\mathcal{I}$ be an instance of fair repetitive scheduling in the agent-invariant setting on (un)related parallel machines with parameters $p_{di}$ and $w_{d}$ for $d \in \mathcal{D}$ and $i \in \mathcal{M}_d$. We construct an instance $\mathcal{I'}$ of makespan minimization with bag constraints using the same idea as for a single machine. The definition of the machines remains the same: for each agent $j$ of instance $\mathcal{I}$, we define a machine $m^j$ in instance $\mathcal{I'}$. The definition of the jobs in $\mathcal{I'}$ is a bit more subtle. Based on Lemma~\ref{lem:cmaxoptscheds}, we can restrict ourselves to $C_{\max}$-optimal schedules. Consider an arbitrary day $d \in \mathcal{D}$ and let $n_i^d$ be the number of jobs assigned to machine $i$ in the $C_{\max}$-optimal schedule for day $d$. For each machine $i$ and day $d$, we define $n_i^d$ many jobs represented by $(d,i,t)$ with $t=1,\dots,n_i^d$ and processing time $q_{dit} = tp_{di}w_{d}$, which is the weighted completion time of any job that is scheduled in the $t$-th time slot of machine $i$ on day $d$. Hence, the number of machines in $\mathcal{I'}$ is still $n$ and the number of jobs is the number of total time slots used which is $nD$. Again, the jobs belonging to time slots within a day form a bag, resulting in $D$ many bags of size $n$ each.

 In the second part of the reduction, we need to show how to translate a solution for $\mathcal{I}$ to a solution for $\mathcal{I'}$ while maintaining the same objective value (and vice versa). This follows the same arguments as the proof of Theorem~\ref{thm:jobinvptas} with a small adjustment. Let $\sigma$ be a feasible schedule for instance $\mathcal{I}$ that is $C_{\max}$-optimal on each day, with $\sigma_d(j,i,t) = 1$ if the job of agent $j$ is scheduled in the $t$-th time slot of machine $i$ on day~$d$ and $\sigma_d(j,i,t) = 0$ otherwise.
The objective value of the schedule based on $\sigma$ is
    \[
    \max_{j = 1,\dots,n} \sum_{d \in \mathcal{D}}\sum_{i\in\mathcal{M}_d}\sum_{t=1}^{n_i^d} \sigma_d(j,i,t)tp_{di}w_{d}.
    \]
Again, reinterpreting $\sigma$ gives a feasible schedule for $\mathcal{I'}$ with $\sigma_d(j,i,t) = 1$ iff job $(d,i,t)$ is assigned to machine $m^j$. The maximum load over all machines is
    \[
    \max_{j = 1,\dots,n} \sum_{d \in \mathcal{D}}\sum_{i\in\mathcal{M}_d}\sum_{t=1}^{n_i^d} \sigma_d(j,i,t)tp_{di}w_{d}.
    \]
The feasibility of $\sigma$ for $\mathcal{I'}$ follows from the fact that  for each agent $j$ exactly one job is scheduled in some time slot per day $d$, so each machine $m^j$ receives one job $(d,i,t)$ from the bag corresponding to day $d$. The other direction of the equivalence follows from the same argument, using again that each bag contains $n$ jobs and that there are $n$ machines. Together with Lemma~\ref{lem:cmaxoptscheds}, the optimal objective values of $\mathcal{I}$ and $\mathcal{I'}$ coincide, and any $\rho$-approximate solution for $\mathcal{I'}$ translates into a $\rho$-approximate solution for $\mathcal{I}$.

Thus, the polynomial time approximation scheme introduced for makespan minimization with bag constraints by Das and Wiese~\cite{2017DasWieseMinMakespanBagConstraints} can be used to obtain a $(1+\epsilon)$-approximation algorithm for fair repetitive scheduling on (un)related parallel machines in the agent-invariant setting with running time $D^2\left( \frac{n^2D}{\epsilon}\right)^{\mathcal{O}(\frac{1}{\epsilon^2}\log(\frac{1}{\epsilon}))}$ and using the algorithm by Grage et al.~\cite{grage2019eptas}, this running time improves to be of the form $\mathrm{poly}(n,D)f(1/\epsilon)$. In addition, the instance $\mathcal{I'}$ can be constructed in time polynomial in $n$, $D$ and the number of machines, as the $n$ smallest slots of a day can be computed in time $O(nm)$.
\end{proof}

\section{Approximation via time-indexed LP}
\label{sec:approxtimeind}

In this section, we present approximation algorithms for preemptive and non-preemptive fair repetitive scheduling in various machine environments. To this end, we first present a time-indexed linear programming relaxation which we use both in the design and the analysis of the algorithms. Throughout this section, we assume that all processing times are positive.

\subsection{The LP relaxation}
\label{sec:lp}

We first assume that all processing times and release times are integral, and drop this assumption below. For each day $d \in \mathcal{D}$, we discretize time into periods $[t,t+1)$ with $t=0,1,\dots,T_d$ and $T_d+1$ being the planning horizon of day $d$, i.e., $T_d + 1 := \max_{j \in \J} r_{jd} + \sum_{j\in \J}\max_{i \in \mathcal{M}_d}p_{jdi}$.
We may restrict ourselves to schedules in which all jobs of day $d$ complete by this time. To this end, consider a schedule and a period after the last release time $\max_{j} r_{jd}$ in which all machines idle although some job is not yet completed. Shifting everything that is scheduled after this period to the left by the length of the period respects all release times and does not increase any completion time. After removing all such periods, at least one machine is busy at any point in time between the last release time and the last completion time. Since the total time for which the job of agent $j$ is processed on day $d$, summed over all machines, is at most $\max_{i} p_{jdi}$, the last job completes by time $T_d+1$.

Let $y_{jdti}$ be the decision variable denoting the fraction of machine $i$ being allocated to the job of agent $j$ in the interval $[t,t+1)$ on day $d$. Let $\sigma$ be a feasible (preemptive) schedule with completion times $C_{jd}^{\sigma}$. Then, the following expression (also known as mean busy time) is a lower bound on $C_{jd}^{\sigma}$ for the $y_{jdti}$ variables corresponding to~$\sigma$ \cite{dyer1990formulating,2002SchulzSkutellaUnrelatedMachinesRandomizedRounding}:
\begin{equation}
    \sum_{t\leq T_d}\sum_{i \in \mathcal{M}_d}\frac{y_{jdti}}{p_{jdi}} \left(t + \frac{1}{2}\right)
\end{equation}
This motivates the linear programming formulation:
\begin{align}
    \min \ \  &  z,   \tag{LP} \label{lp}  \\
     \text{s.t.}\ \ &
    z \geq \sum_{d\in\mathcal{D}} w_{jd} C_{jd}, &&  {\forall j \in \mathcal{J}} \label{lp:es:timedependent:minsumofcompl}
    \\
    & \sum_{t\leq T_d} \sum_{i \in \mathcal{M}_d} \frac{y_{jdti}}{p_{jdi}} = 1, &&    {\forall j \in\mathcal{J}, d\in \mathcal{D}}
    \label{lp:es:timedependent:processfulljob}
    \\
    & \sum_{j \in \mathcal{J}} y_{jdti} \leq 1 , && {\forall d \in \mathcal{D}, t \leq T_d, i \in \mathcal{M}_d}
    \label{lp:es:timedependent:machinespeed1}\\
    & \sum_{i \in \mathcal{M}_d} y_{jdti} \leq 1 , && {\forall j \in \mathcal{J}, d \in \mathcal{D}, t \leq T_d}
    \label{lp:es:timedependent:nosimultaneity}\\
    & C_{jd} \geq \sum_{t\leq T_d}\sum_{i \in \mathcal{M}_d} \frac{y_{jdti}}{p_{jdi}} \left(t + \frac{1}{2}\right), && {\forall j \in \mathcal{J}, d\in \mathcal{D}}
    \label{lp:es:timedependent:completiontime}
    \\
    & C_{jd} \geq \sum_{t\leq T_d}\sum_{i \in \mathcal{M}_d}y_{jdti}, && { \forall j \in \mathcal{J}, d\in \mathcal{D}}  \label{lp:es:timedependent:completiontimebound}
    \\
    & y_{jdti} \geq 0, &&   \forall j \in\mathcal{J}, d\in \mathcal{D}, t \in [r_{jd}, T_d], i \in \mathcal{M}_d
    \label{lp:es:timedependent:yjdtgreater0}
    \\
    & y_{jdti} = 0, &&  \forall j \in{\mathcal{J}, d\in \mathcal{D}, t \leq r_{jd}-1, i \in \mathcal{M}_d}
    \label{lp:es:timedependent:notbeforerelease}
\end{align}
Constraint~\eqref{lp:es:timedependent:minsumofcompl} defines the objective function as the maximum of the weighted sum of the daily completion times over all agents. Constraints~\eqref{lp:es:timedependent:processfulljob}-\eqref{lp:es:timedependent:nosimultaneity} ensure that every day each job is fully scheduled while a job only runs on one machine at a time and that on each machine the total volume in each time interval is at most $1$. Constraints~\eqref{lp:es:timedependent:completiontime} and \eqref{lp:es:timedependent:completiontimebound} define the completion time of the solution to~\eqref{lp}. Constraints~\eqref{lp:es:timedependent:yjdtgreater0} and~\eqref{lp:es:timedependent:notbeforerelease} ensure non-negativity of each $y_{jdti}$ and that no job is processed before its release time.

Note that the number of variables in this relaxation is exponential due to the time horizons depending on the processing times, and that it requires integral data. This can be overcome with the standard trick of using intervals with geometrically increasing size while losing a factor of $1+2\delta$ in the objective value. Such interval-indexed formulations go back to Hall et al.~\cite{HallSSW97} and have been used, e.g., for scheduling on unrelated machines~\cite{2002SchulzSkutellaUnrelatedMachinesRandomizedRounding}. In combination with $\alpha$-points and slow-motion schedules, they have been used for the generalized preemptive open shop problem~\cite{QueyranneS02} and for polytope scheduling~\cite{JagerLM26,LindermayrLM2026}.
Let $\delta\in(0,\tfrac12]$, let $p_{\min}:=\min_{j,d,i}p_{jdi}$ be the smallest processing time and let $H_d:=\max_{j \in \J} r_{jd} + \sum_{j\in \J}\max_{i \in \mathcal{M}_d}p_{jdi}$ denote the planning horizon of day $d$. We discretize the time horizon for each day $d$ into intervals $I^d_\ell=[\tau^d_{\ell-1},\tau^d_\ell)$ for $\ell=1,\dots,L_d$, whose endpoints $0=\tau^d_0<\tau^d_1<\dots<\tau^d_{L_d}=H_d$ are
\begin{itemize}
    \item the points $0$ and $H_d$,
    \item the points $\delta p_{\min}(1+\delta)^{q}$ for $q=0,1,2,\dots$ that are smaller than $H_d$, and
    \item all release times $r_{jd}$, $j\in\J$, of day $d$.
\end{itemize}
That is, the first interval ends at the latest at $\delta p_{\min}$, the following intervals grow by a factor of at most $1+\delta$, and we split the intervals at release times. Let $y_{jd\ell i}$ be the decision variable denoting the amount of time that machine $i$ processes the job of agent $j$ in the interval $I^d_\ell$ on day $d$. In contrast to~\eqref{lp}, we charge the processing within an interval at its right endpoint $\tau^d_\ell$ instead of its midpoint. This gives the following \emph{geometric LP}, in which every constraint carries the number of its counterpart in~\eqref{lp}:
\begin{align}
    \min \ \  &  z,   \tag{LP$_\delta$} \label{lpdelta}  \\
     \text{s.t.}\ \ &
    z \geq \sum_{d\in\mathcal{D}} w_{jd} C_{jd}, &&  {\forall j \in \mathcal{J}} \tag{\ref{lp:es:timedependent:minsumofcompl}$_\delta$}
    \\
    & \sum_{\ell\leq L_d} \sum_{i \in \mathcal{M}_d} \frac{y_{jd\ell i}}{p_{jdi}} = 1, &&    {\forall j \in\mathcal{J}, d\in \mathcal{D}}
    \tag{\ref{lp:es:timedependent:processfulljob}$_\delta$}
    \\
    & \sum_{j \in \mathcal{J}} y_{jd\ell i} \leq |I^d_\ell| , && {\forall d \in \mathcal{D}, \ell \leq L_d, i \in \mathcal{M}_d}
    \tag{\ref{lp:es:timedependent:machinespeed1}$_\delta$}\\
    & \sum_{i \in \mathcal{M}_d} y_{jd\ell i} \leq |I^d_\ell| , && {\forall j \in \mathcal{J}, d \in \mathcal{D}, \ell \leq L_d}
    \tag{\ref{lp:es:timedependent:nosimultaneity}$_\delta$}\\
    & C_{jd} \geq \sum_{\ell\leq L_d}\sum_{i \in \mathcal{M}_d} \frac{y_{jd\ell i}}{p_{jdi}}\, \tau^d_\ell, && {\forall j \in \mathcal{J}, d\in \mathcal{D}}
    \tag{\ref{lp:es:timedependent:completiontime}$_\delta$}
    \\
    & C_{jd} \geq \sum_{\ell\leq L_d}\sum_{i \in \mathcal{M}_d}y_{jd\ell i}, && { \forall j \in \mathcal{J}, d\in \mathcal{D}}  \tag{\ref{lp:es:timedependent:completiontimebound}$_\delta$}
    \\
    & y_{jd\ell i} \geq 0, &&   \forall j \in\mathcal{J}, d\in \mathcal{D}, \ell \leq L_d, i \in \mathcal{M}_d
    \tag{\ref{lp:es:timedependent:yjdtgreater0}$_\delta$}
    \\
    & y_{jd\ell i} = 0, &&  \forall j \in\mathcal{J}, d\in \mathcal{D}, i \in \mathcal{M}_d, \ell \leq L_d \text{ with } \tau^d_{\ell} \leq r_{jd}
    \tag{\ref{lp:es:timedependent:notbeforerelease}$_\delta$}
\end{align}
Recall that release times are interval endpoints. Thus, every interval lies either completely before or completely after the release time of a job. Since~\eqref{lpdelta} charges all processing within an interval at the right endpoint of the interval, it is no longer a relaxation. However, the next lemma shows that we lose only a factor of $1+2\delta$. Similar statements for interval-indexed formulations can be found, e.g., in~\cite{2002SchulzSkutellaUnrelatedMachinesRandomizedRounding,QueyranneS02,JagerLM26}. For completeness, we give a proof for our formulation.

\begin{lemma}
\label{lem:geomlp}
Let $\delta\in(0,\tfrac12]$. The number of variables and constraints of~\eqref{lpdelta} is polynomial in the input size and $1/\delta$, and its optimal objective value satisfies $\zLP \leq (1+2\delta)\,\OPT$, where $\OPT$ is the optimal objective value of a preemptive schedule. If we replace Constraint~\gref{lp:es:timedependent:completiontime} by the stronger Constraint~\gref{eq:lp-ct-ident} below, the same holds for the optimal objective value $\OPT$ of a non-preemptive schedule.
\end{lemma}

\begin{proof}
We first bound the size of the LP. The number of intervals of day $d$ is at most $n+2$ plus the number of points $\delta p_{\min}(1+\delta)^{q}$ below $H_d$, which is at most $1+\log_{1+\delta}\big(H_d/(\delta p_{\min})\big)$. Since $\ln(1+\delta)\geq \delta/2$ for $\delta\in(0,\tfrac12]$, we have
\[
L_d \ \leq\ n+3+\frac{2}{\delta}\,\ln\!\Big(\frac{H_d}{\delta\, p_{\min}}\Big),
\]
which is polynomial in the input size and $1/\delta$. The LP has $n\cdot|\mathcal{M}_d|\cdot L_d$ variables $y_{jd\ell i}$ and $O(n\cdot|\mathcal{M}_d|\cdot L_d)$ constraints for each day $d$.

Next, we prove the bound on the objective value. To this end, we first observe that for every day $d$, every interval $I^d_\ell$ and every point in time $t\in I^d_\ell$, we have
\[
\tau^d_\ell \ \leq\ (1+\delta)\,t+\delta p_{\min}.
\]
If $\tau^d_\ell\leq \delta p_{\min}$, there is nothing to show. Otherwise, $I^d_\ell$ is contained in an interval of the form $\big[\delta p_{\min}(1+\delta)^{q},\delta p_{\min}(1+\delta)^{q+1}\big)$ for some integer $q\geq 0$, as the additional endpoints only refine the intervals, and thus $\tau^d_\ell\leq (1+\delta)\,\delta p_{\min}(1+\delta)^{q}\leq(1+\delta)\,t$.

Let $\sigma$ be an optimal preemptive schedule with completion times $C^\sigma_{jd}$ in which all jobs of day $d$ complete by time $H_d$, and let $y_{jd\ell i}$ be the amount of time for which machine $i$ processes the job of agent $j$ during $I^d_\ell$ on day $d$. We show that $y$ together with $C_{jd}:=(1+2\delta)C^\sigma_{jd}$ and $z:=(1+2\delta)\OPT$ is a feasible solution to~\eqref{lpdelta}. Constraint~\gref{lp:es:timedependent:processfulljob} holds as every job is completely processed, Constraint~\gref{lp:es:timedependent:machinespeed1} holds as a machine processes at most one job at a time, and Constraint~\gref{lp:es:timedependent:nosimultaneity} holds as a job is processed by at most one machine at a time. Since the release times are interval endpoints and no job is processed before its release time, Constraint~\gref{lp:es:timedependent:notbeforerelease} is satisfied as well. Constraint~\gref{lp:es:timedependent:minsumofcompl} holds by the choice of $z$, and Constraint~\gref{lp:es:timedependent:completiontimebound} holds since a job cannot complete before it has been processed for $\sum_{\ell}\sum_{i}y_{jd\ell i}$ time units.

It remains to consider Constraint~\gref{lp:es:timedependent:completiontime}. To this end, fix a job $j$ and a day $d$, and consider an interval $I^d_\ell$ with $y_{jd\ell i}>0$ for some machine $i$. Then, the job is processed at some point in time $t\in I^d_\ell$ with $t<C^\sigma_{jd}$. By the above observation on the interval endpoints, we have $\tau^d_\ell\leq(1+\delta)\,t+\delta p_{\min}\leq (1+\delta)\,C^\sigma_{jd}+\delta p_{\min}$. Moreover, $p_{\min}\leq C^\sigma_{jd}$, as the job has to be processed for at least $\min_i p_{jdi}\geq p_{\min}$ time units and is never processed by two machines at the same time. Hence, $\tau^d_\ell\leq(1+2\delta)\,C^\sigma_{jd}$ for all these intervals, and with Constraint~\gref{lp:es:timedependent:processfulljob} we obtain
\[
\sum_{\ell\leq L_d}\sum_{i \in \mathcal{M}_d}\frac{y_{jd\ell i}}{p_{jdi}}\,\tau^d_\ell
\ \leq\ (1+2\delta)\,C^\sigma_{jd}\sum_{\ell\leq L_d}\sum_{i \in \mathcal{M}_d}\frac{y_{jd\ell i}}{p_{jdi}}
\ =\ (1+2\delta)\,C^\sigma_{jd}\ =\ C_{jd}.
\]
We conclude that $\zLP\leq z= (1+2\delta)\OPT$.

Finally, let $\sigma$ be an optimal non-preemptive schedule and consider Constraint~\gref{eq:lp-ct-ident}. Here, we need a more careful estimate. Suppose that the job of agent $j$ is processed on machine $i$ on day $d$ and is started at time $S:=C^\sigma_{jd}-p_{jdi}$. For an interval $I^d_\ell$ with $y_{jd\ell i}>0$, let $[a_\ell,b_\ell):=I^d_\ell\cap[S,C^\sigma_{jd})$ be the part of the interval in which the job is processed, i.e., $y_{jd\ell i}=b_\ell-a_\ell$. Applying the above observation on the interval endpoints to the midpoint of this part gives $\tau^d_\ell\leq(1+\delta)\cdot\tfrac12(a_\ell+b_\ell)+\delta p_{\min}$. Since these parts partition $[S,C^\sigma_{jd})$, we obtain
\begin{align*}
\sum_{\ell\leq L_d} y_{jd\ell i}\,\tau^d_\ell
\ &\leq\ (1+\delta)\sum_{\ell}\tfrac12\big(b_\ell^2-a_\ell^2\big)+\delta p_{\min}\,p_{jdi}
\ =\ (1+\delta)\cdot\tfrac12\big((C^\sigma_{jd})^2-S^2\big)+\delta p_{\min}\,p_{jdi}\\
&=\ (1+\delta)\,p_{jdi}\big(C^\sigma_{jd}-\tfrac12 p_{jdi}\big)+\delta p_{\min}\,p_{jdi}.
\end{align*}
We divide by $p_{jdi}$ and add the second term of~\gref{eq:lp-ct-ident}, which equals $\tfrac12 p_{jdi}$. Hence, the right-hand side of~\gref{eq:lp-ct-ident} is at most
\[
(1+\delta)\big(C^\sigma_{jd}-\tfrac12 p_{jdi}\big)+\delta p_{\min}+\tfrac12 p_{jdi}\ \leq\ (1+\delta)\,C^\sigma_{jd}+\delta p_{\min}\ \leq\ (1+2\delta)\,C^\sigma_{jd},
\]
and the claim follows as before.
\end{proof}

In the following, we describe and analyze our algorithms using the unit-sized interval formulation~\eqref{lp}. That is, we consider an optimal solution $(y^{\mathrm{LP}},C^{\mathrm{LP}},z^{\mathrm{LP}})$ of~\eqref{lp} and show that the computed schedule has an objective value of $z^{ALG}\leq\rho\,\zLP$ for some $\rho< 6$. At the end of each proof, we argue that the analysis carries over to an optimal solution of~\eqref{lpdelta}. For $\delta:=\min\{\tfrac12,\tfrac{\epsilon}{12}\}$, such a solution can be computed in polynomial time, and Lemma~\ref{lem:geomlp} then yields
\[
z^{ALG}\ \leq\ \rho\,\zLP\ \leq\ \rho\,(1+2\delta)\,\OPT\ \leq\ (\rho+\epsilon)\,\OPT .
\]

The key ingredient of our algorithms for the unrelated and identical parallel machine environment is the concept of $\alpha$-points which was introduced by Phillips et al.~\cite{PhillipsSW98} and Hall et al.~\cite{DBLP:conf/soda/HallSW96} and was used to obtain constant factor approximation algorithms for minimizing the sum of weighted completion times (on a single day) in many different machine environments and for different types of job characteristics, cf.~e.g.,~\cite{2006SkutellaListSchedAlphaPoints,2002SchulzSkutellaUnrelatedMachinesRandomizedRounding,DBLP:journals/siamdm/GoemansQSSW02,LindermayrLM2026,DBLP:conf/esa/SchulzV16}.
The $\alpha$-point of job $j$ with respect to a feasible (preemptive) schedule (we use~\eqref{lp}) is the earliest interval endpoint $t$ such that an $\alpha$-fraction of the processing requirement of $j$ has been processed before time $t$. Formally, the $\alpha$-point of job $j$ on day $d$ with respect to a solution $(y^{\mathrm{LP}},C^{\mathrm{LP}},z^{\mathrm{LP}})$ of~\eqref{lp} is defined as
\[
t_j^d(\alpha) := \min_{t=1,\dots,T_d+1}\left\{t \;\middle|\;  \sum_{t' < t} \sum_{i \in \mathcal{M}_d} \frac{y^{\mathrm{LP}}_{jdt'i}}{p_{jdi}} \geq \alpha \right\}.
\]
That is, the $\alpha$-point is the first interval endpoint by which at least an \(\alpha\)-fraction of the job has been processed. Accordingly, we define the $\alpha$-point with respect to a solution of~\eqref{lpdelta}, which we denote by $t_j^{d,\delta}(\alpha)$, as the right endpoint of the first interval at the end of which an $\alpha$-fraction of the job has been processed, i.e.,
\[
t_j^{d,\delta}(\alpha) := \min_{\ell=1,\dots,L_d}\left\{\tau^d_\ell \;\middle|\;  \sum_{\ell' \leq \ell} \sum_{i \in \mathcal{M}_d} \frac{y^{\mathrm{LP}}_{jd\ell'i}}{p_{jdi}} \geq \alpha \right\}.
\]

\subsection{Unrelated parallel machines}

We now proceed to present our approximation algorithms. First, we consider preemptive fair repetitive scheduling in the unrelated parallel machine environment. Our algorithm is inspired by the concept of slow-motion schedules introduced by Schulz and Skutella~\cite{SchulzS97} in the context of minimizing the sum of weighted completion times. Slow-motion schedules based on $\alpha$-points have also been used for the generalized preemptive open shop problem~\cite{QueyranneS02} and for polytope scheduling~\cite{JagerLM26,LindermayrLM2026}. The idea is to fix an $\alpha$ and stretch time by a factor $1/\alpha$ to construct a preemptive schedule guaranteeing that each job can be completed within a constant factor times its $\alpha$-point.

\paragraph{Algorithm 1: Slow-Motion based on $\alpha$-points $t_j^d(\alpha)$.}
\begin{enumerate}
    \item Compute an optimal solution $(y^{\mathrm{LP}},C^{\mathrm{LP}},z^{\mathrm{LP}})$ of~\eqref{lp}.
    \item Fix an $\alpha \in (0,1)$ and compute the $\alpha$-points.
    \item For all days $d$ and jobs $j$, increase the LP allocation by a factor $1/\alpha$ for all time intervals till the $\alpha$-point and reduce it to $0$ afterwards, that is, set $\hat{y}_{jdti} = \frac{1}{\alpha} y^{\mathrm{LP}}_{jdti}$ if $t <  t_j^d(\alpha)$, and otherwise set $\hat{y}_{jdti} = 0$.
    \item Slow down the LP schedule by the factor $1/\alpha$. More precisely, consider interval $[t,t+1)$ and map the allocation $\hat{y}$ in this interval to $[\frac{t}{\alpha}, \frac{t+1}{\alpha})$.
    \item For each stretched interval, schedule the allocation $\hat y$ within the interval so that no machine runs two jobs and no job runs on two machines at once.
\end{enumerate}

\begin{theorem}
\label{thm:unr-p}
        Slow-Motion based on $\alpha$-points with $\alpha = 1/2$ is a  $(4+\epsilon)$-approximation for preemptive fair repetitive scheduling on unrelated machines with release times.
\end{theorem}

On a high level, the analysis has two ingredients which both hold for every single job and day. First, the $\alpha$-point of a job cannot be much later than its LP completion time, since at least a $(1-\alpha)$-fraction of the job is processed in the period that ends at the $\alpha$-point or later. Second, the slow-motion schedule completes every job at the latest at $1/\alpha$ times its $\alpha$-point. The reason is that stretching time by a factor $1/\alpha$ provides sufficient time to process the $\alpha$-fraction that a job receives until its $\alpha$-point $1/\alpha$ times, i.e., to process the entire job. The feasibility within a stretched interval follows from a classical result on preemptive open shop scheduling. Combining both ingredients gives $C^{ALG}_{jd}\leq \frac{1}{\alpha(1-\alpha)}C^{\mathrm{LP}}_{jd}$, and this bound carries over to the weighted sum over the days and the maximum over the agents.

\begin{proof}
We prove the approximation factor for an arbitrary $\alpha \geq 1/2$ and later argue that this factor is minimized when $\alpha = 1/2$. We start by showing that for any day $d \in \mathcal{D}$ and job $j \in \mathcal{J}$ the following bound holds:
    \begin{equation}
        t_j^d(\alpha) \leq \frac{1}{1-\alpha}C^{\mathrm{LP}}_{jd} \label{eq:alphapoint}
    \end{equation}
    Bounds of this type are standard for $\alpha$-points, cf.~e.g.~\cite{Goemans97,SchulzS97,QueyranneS02}.
    First, observe that by the definition of the $\alpha$-points, we know that at least a $(1-\alpha)$-fraction of the processing requirement of job $j$ on day $d$ is processed in the period $[t_j^d(\alpha)-1,t_j^d(\alpha))$ or later. More formally, this means that $\sum_{t \geq t_j^d(\alpha)-1} \sum_{i \in \mathcal{M}_d} \frac{y^{\mathrm{LP}}_{jdti}}{p_{jdi}} \geq 1-\alpha$. We now use Constraints~\eqref{lp:es:timedependent:processfulljob} and~\eqref{lp:es:timedependent:completiontime} to derive the desired bound:
    \begin{align*}
               C^{\mathrm{LP}}_{jd} & \ge \sum_{t \leq T_d}\sum_{i \in \mathcal{M}_d}\frac{y^{\mathrm{LP}}_{jdti}}{p_{jdi}} \left(t + \frac{1}{2}\right) \\
               & {}= \frac12 + \sum_{t \leq T_d}\sum_{i \in \mathcal{M}_d}\frac{y^{\mathrm{LP}}_{jdti}}{p_{jdi}}\, t \\
               & \geq \frac12 + \left(t_j^d(\alpha)-1\right) \sum_{t \geq t_j^d(\alpha)-1} \sum_{i \in \mathcal{M}_d}\frac{y^{\mathrm{LP}}_{jdti}}{p_{jdi}} \\
               & {}\geq \frac12 + (1-\alpha)\left(t_j^d(\alpha)-1\right) \\
               & \geq (1-\alpha)t_j^d(\alpha)
    \end{align*}
    In the last inequality, we used that $\alpha\geq 1/2$.
    Now, let $C^{ALG}_{jd}$ be the completion time of the job $j$ on day $d$ according to the constructed schedule. First, observe that by definition of the $\alpha$-points, we have that
    \[\frac{1}{\alpha}\sum_{t < t_j^d(\alpha)}\sum_{i \in \mathcal{M}_d}\frac{y^{\mathrm{LP}}_{jdti}}{p_{jdi}} \geq 1.\]
    Hence, all jobs complete by their $\alpha$-points in the intermediate (infeasible) schedule with increased machine capacity per time slot, where we discard any allocation beyond the completion of a job.  It remains to argue feasibility of the final schedule. Consider a stretched interval
$W = [\tfrac{t}{\alpha}, \tfrac{t+1}{\alpha})$ of length $1/\alpha$.
Constraints \eqref{lp:es:timedependent:machinespeed1} and
\eqref{lp:es:timedependent:nosimultaneity} bound the load within $W$
of every machine and every job by $1/\alpha$. Realizing this
allocation is thus a preemptive open-shop instance, whose optimal
makespan equals the maximum of the largest machine and job load
\cite{gonzalez1976open} and hence is at most $1/\alpha$. Thus, the processing assigned to each stretched interval $W$ fits within $W$, and concatenating the intervals yields a
feasible schedule. This schedule respects the release times: by Constraint~\eqref{lp:es:timedependent:notbeforerelease}, job $j$ only receives a positive allocation in periods $[t,t+1)$ with $t\geq r_{jd}$, and the corresponding stretched intervals start at time $t/\alpha\geq t$.

We now finish the proof by giving an upper bound on each individual job completion time.
By the final step of the algorithm, we immediately get that
    \[C^{ALG}_{jd} \leq \frac{1}{\alpha}t_j^d(\alpha).\]
    Now, let $z^{ALG}$ be the maximum cumulative completion time. The above bounds give us the following final bound:
    \begin{align*}
        z^{ALG} & = \max_{j \in \mathcal{J}}\sum_{d \in \mathcal{D}}w_{jd}C^{ALG}_{jd} \\
        & \leq \max_{j \in \mathcal{J}}\sum_{d \in \mathcal{D}}w_{jd}\frac{1}{\alpha}t_j^d(\alpha) \\
        & \leq  \max_{j \in \mathcal{J}}\sum_{d \in \mathcal{D}}w_{jd}\frac{1}{\alpha(1-\alpha)}C^{\mathrm{LP}}_{jd} \\
        & \leq \frac{1}{\alpha(1-\alpha)}z^{\mathrm{LP}}.
    \end{align*}
    Choosing $\alpha=1/2$ minimizes this factor leading to an approximation guarantee of $4$ relative to $\zLP$.

    It remains to argue that the analysis carries over to an optimal solution of~\eqref{lpdelta}. In this case, Algorithm~1 uses the $\alpha$-points $t_j^{d,\delta}(\alpha)$, increases the allocation in all intervals $I^d_\ell$ with $\tau^d_\ell\leq t_j^{d,\delta}(\alpha)$ and maps the interval $I^d_\ell$ to $[\frac{\tau^d_{\ell-1}}{\alpha},\frac{\tau^d_\ell}{\alpha})$. By definition of the $\alpha$-points, at least a $(1-\alpha)$-fraction of job $j$ is processed in intervals with $\tau^d_\ell\geq t_j^{d,\delta}(\alpha)$. Since Constraint~\gref{lp:es:timedependent:completiontime} charges the processing within an interval at its right endpoint, we obtain
    \[
        C^{\mathrm{LP}}_{jd} \ \geq\ \sum_{\ell \leq L_d}\sum_{i \in \mathcal{M}_d}\frac{y^{\mathrm{LP}}_{jd\ell i}}{p_{jdi}}\, \tau^d_\ell \ \geq\ t_j^{d,\delta}(\alpha) \sum_{\ell:\, \tau^d_\ell \geq t_j^{d,\delta}(\alpha)} \sum_{i \in \mathcal{M}_d}\frac{y^{\mathrm{LP}}_{jd\ell i}}{p_{jdi}} \ \geq\ (1-\alpha)\,t_j^{d,\delta}(\alpha),
    \]
    i.e., Inequality~\eqref{eq:alphapoint} holds for $t_j^{d,\delta}(\alpha)$. The remaining arguments apply verbatim with $t_j^{d,\delta}(\alpha)$ in place of $t_j^d(\alpha)$ and with Constraints~\gref{lp:es:timedependent:machinespeed1}, \gref{lp:es:timedependent:nosimultaneity} and~\gref{lp:es:timedependent:notbeforerelease}. Here, the load within the stretched interval of $I^d_\ell$ is bounded by its length $|I^d_\ell|/\alpha$, and we use that release times are interval endpoints. Hence, $z^{ALG}\leq 4\,\zLP$ also holds for the optimal objective value $\zLP$ of~\eqref{lpdelta}. By Lemma~\ref{lem:geomlp} and our choice of $\delta$, this yields an approximation guarantee of $4(1+2\delta)\leq 4+\epsilon$. Note that a preemptive open-shop schedule for each stretched interval can be computed in polynomial time~\cite{gonzalez1976open}.
    \end{proof}

\subsection{Identical parallel machines}

Next, we consider the identical parallel machine environment in which the processing times, release times and weights solely depend on the job and the day. We denote the number of machines by $m$. We show that in this setting, $\alpha$-points can be used to obtain constant factor approximation guarantees for non-preemptive schedules with and without release times. We strengthen the LP by observing that the bound on the completion times (Inequality~\eqref{lp:es:timedependent:completiontime}) can be improved when jobs must be scheduled non-preemptively:
\begin{equation}
\label{eq:lp-ct-ident}
\tag{6'}
    C_{jd} \geq \sum_{t \leq T_d}\sum_{i \in \mathcal{M}_d}\left(\frac{y_{jdti}}{p_{jdi}} \left(t + \frac{1}{2}\right) + \frac{y_{jdti}}{2} \right).
\end{equation}
This improved inequality was shown in~\cite{2002SchulzSkutellaUnrelatedMachinesRandomizedRounding}. The first term of the right-hand side is the midpoint of the interval in which job $j$ is processed. By Constraint~\eqref{lp:es:timedependent:processfulljob}, the second term is equal to half the processing time and, therefore, the two terms sum up to the completion time. In~\eqref{lpdelta}, we strengthen Constraint~\gref{lp:es:timedependent:completiontime} accordingly, where we again charge the processing at the right endpoint of the interval:
\begin{equation}
\tag{\ref{eq:lp-ct-ident}$_\delta$}
    C_{jd} \geq \sum_{\ell \leq L_d}\sum_{i \in \mathcal{M}_d}\left(\frac{y_{jd\ell i}}{p_{jdi}}\, \tau^d_\ell + \frac{y_{jd\ell i}}{2} \right).
\end{equation}
By Lemma~\ref{lem:geomlp}, we still lose only a factor of $1+2\delta$.

The key idea behind our algorithm for this setting is to schedule the jobs in order of their  $\alpha$-points for each individual day (e.g.~\cite{2006SkutellaListSchedAlphaPoints}). List scheduling guided by an optimal solution of an LP relaxation goes back to Hall et al.~\cite{HallSSW97}. We introduce idle time if necessary to cope with release times. More formally, we consider the following algorithm.
\paragraph{Algorithm 2: List scheduling in order of $\alpha$-points.}
\begin{enumerate}
    \item Compute an optimal solution $(y^{\mathrm{LP}},C^{\mathrm{LP}},z^{\mathrm{LP}})$ of~\eqref{lp} with Constraint~\eqref{eq:lp-ct-ident}.
    \item For each day $d \in \mathcal{D}$:
    \begin{enumerate}
        \item Fix an $\alpha \in (0,1)$ and sort the jobs in non-decreasing order of their $\alpha$-points with respect to $(y^{\mathrm{LP}},C^{\mathrm{LP}})$, i.e., $t_1^d(\alpha) \leq \dots \leq t_n^d(\alpha)$.
        \item At any point in time $t$, when a machine $i$ becomes available pick among all unscheduled jobs the one with the smallest value of $t_j^d(\alpha)$ and schedule it on machine $i$ at time $\max\{r_{jd},t\}$ (leaving the machine idle between $t$ and $r_{jd}$ if $r_{jd} > t$).
    \end{enumerate}
\end{enumerate}

To prove that this algorithm is a constant factor approximation algorithm in the identical machine environment, we bound the completion time of job $j$ on day $d$ by a constant times its $\alpha$-point for day $d$ which we can again bound by a constant times the completion time of job $j$ on day $d$ of the solution to the linear programming relaxation. More precisely, a job $j$ starts as soon as the jobs that precede it in the order of $\alpha$-points leave a machine available, which is not later than their average load on the $m$ machines. In the LP solution, an $\alpha$-fraction of each of these jobs is processed before the $\alpha$-point of $j$. Thus, their average load is at most $1/\alpha$ times the $\alpha$-point of $j$. In the presence of release times, the start of job $j$ can additionally be delayed by the latest release time of these jobs, which is again at most the $\alpha$-point of $j$. This additional term changes the best choice of $\alpha$ from $1/2$ to $\sqrt2-1$.

\begin{theorem}
\label{thm:ident-np}
        List scheduling in order of $\alpha$-points with $\alpha =1/2$ is a $(4+\epsilon)$-approximation for non-preemptive fair repetitive scheduling on
        identical parallel machines without release times. In the presence of non-trivial release times, the approximation guarantee is $3+2\sqrt{2}+\epsilon<5.83 +\epsilon$ for $\alpha=\sqrt{2}-1$.
\end{theorem}

\begin{proof}
    The proof follows a similar structure as the proof of Theorem~\ref{thm:unr-p}. Fix an arbitrary day $d \in \mathcal{D}$ and let $C^{ALG}_{jd}$ be the completion time of job $j$ on day $d$ in the schedule computed by Algorithm 2. First, we prove a relation between the $\alpha$-points and the LP completion times for $\alpha\geq 1/3$:

    \begin{align*}
               C^{\mathrm{LP}}_{jd} & \geq \sum_{t \leq T_d}\sum_{i \in \mathcal{M}_d}\left(\frac{y^{\mathrm{LP}}_{jdti}}{p_{jd}} \left(t + \frac{1}{2}\right) + \frac{y^{\mathrm{LP}}_{jdti}}{2} \right) \\
               & {}= \frac12 + \sum_{t \leq T_d}\sum_{i \in \mathcal{M}_d}\frac{y^{\mathrm{LP}}_{jdti}}{p_{jd}}\, t + \frac{1}{2}p_{jd} \\
               & \geq \frac12 + \left(t_j^d(\alpha)-1\right) \sum_{t \geq t_j^d(\alpha)-1} \sum_{i \in \mathcal{M}_d}\frac{y^{\mathrm{LP}}_{jdti}}{p_{jd}} +\frac{1}{2}p_{jd} \\
               & {}\geq \frac12 + (1-\alpha)\left(t_j^d(\alpha)-1\right) + \frac{1}{2}p_{jd} \\
               & \geq (1-\alpha)t_j^d(\alpha) + \frac{1-\alpha}{2}p_{jd}.
    \end{align*}

    Here, the equality follows from Constraint~\eqref{lp:es:timedependent:processfulljob}. In the second to last inequality, we used that $\sum_{t \geq t_j^d(\alpha)-1} \sum_{i \in \mathcal{M}_d} \frac{y^{\mathrm{LP}}_{jdti}}{p_{jd}} \geq 1-\alpha$ by definition of the $\alpha$-points. The last inequality is equivalent to $\alpha(2+p_{jd})\geq 1$, which holds for $\alpha\geq 1/3$ since $p_{jd}\geq 1$.

    We next derive an upper bound of $C^{ALG}_{jd}$ in the setting without release times. By the greedy nature of the algorithm, the starting time of job $j$ on day $d$ can be no later than the average load of the machines before considering job~$j$: until job $j$ is started, all $m$ machines are busy processing jobs that precede $j$ in the order. Hence, we have
    \[C_{jd}^{ALG} \leq \sum_{k:t_k^d(\alpha) \leq t_j^d(\alpha)}\frac{p_{kd}}{m}+p_{jd}.\]
    Observe that the $\alpha$-point of job $j$ on day $d$ can also be related to the average load by noticing that an $\alpha$-fraction of all jobs with a smaller $\alpha$-point must be processed before $t_j^d(\alpha)$ in the LP solution, in which the $m$ machines process a volume of at most $m\cdot t_j^d(\alpha)$ until then by Constraint~\eqref{lp:es:timedependent:machinespeed1}. Therefore, we get
    \[C_{jd}^{ALG} \leq \frac{1}{\alpha}t^d_j(\alpha)+p_{jd}.\]
    Finally, using the upper bound on $t^d_j(\alpha)$, we can bound $C_{jd}^{ALG}$ with respect to $C^{\mathrm{LP}}_{jd}$ and get
    \[C_{jd}^{ALG} \leq \frac{1}{\alpha(1-\alpha)}C^{\mathrm{LP}}_{jd}+\frac{2\alpha-1}{2\alpha}p_{jd}.\]
    For $\alpha = 1/2$, this gives the final argument of the proof:
        \begin{align}
        z^{ALG} & = \max_{j \in \mathcal{J}}\sum_{d \in \mathcal{D}}w_{jd}C^{ALG}_{jd}
        \leq \max_{j \in \mathcal{J}}\sum_{d \in \mathcal{D}}4w_{jd}C^{\mathrm{LP}}_{jd}
        \leq  4z^{\mathrm{LP}}. \label{eq:final-ident}
    \end{align}

    In the presence of non-trivial release times, we need a different bound on the starting time of job $j$ on day $d$. Note that in the worst case this starting time is
    \[\max_{k:t_k^d(\alpha)\leq t_j^d(\alpha)}r_{kd} + \sum_{k:t_k^d(\alpha) \leq t_j^d(\alpha)}\frac{p_{kd}}{m}.\]
    To see this, observe that any idle time on a machine before job $j$ is started ends with the release time of a job that precedes $j$ in the order, and from then on the machine is busy. Hence, every machine becomes available for job $j$ at the latest at the maximum of these release times plus the total processing time of the preceding jobs assigned to it, and job $j$ is started on the machine that becomes available first.
    By definition of the $\alpha$-points and Constraint~\eqref{lp:es:timedependent:notbeforerelease}, we know that $\max_{k: t_k^d(\alpha)\leq t_j^d(\alpha)}r_{kd} \leq \max_{k: t_k^d(\alpha)\leq t_j^d(\alpha)}t_k^d(\alpha) \leq t_j^d(\alpha)$. Thus, we get the following bound for $C_{jd}^{ALG}$:
    \begin{align*}
    C_{jd}^{ALG} & \leq \frac{1+\alpha}{\alpha}t^d_j(\alpha)+p_{jd} \\
    & \leq \frac{1+\alpha}{\alpha(1-\alpha)}C_{jd}^{\mathrm{LP}} + \frac{1}{2}p_{jd}-\frac{1}{2\alpha}p_{jd}.
    \end{align*}
    The last two terms sum up to a non-positive value, and the factor in front of $C_{jd}^{\mathrm{LP}}$ is minimized for $\alpha = \sqrt{2}-1$, which gives an approximation factor of $3+2\sqrt{2}$ relative to $\zLP$, by the same calculation as in~\eqref{eq:final-ident}. Note that $\sqrt{2}-1\geq 1/3$.

    It remains to argue that the analysis carries over to an optimal solution of~\eqref{lpdelta} with Constraint~\gref{eq:lp-ct-ident}. Here, Algorithm~2 sorts the jobs by their $\alpha$-points $t_j^{d,\delta}(\alpha)$. By Constraint~\gref{lp:es:timedependent:processfulljob} and the definition of these $\alpha$-points, we have
    \[
        C^{\mathrm{LP}}_{jd} \ \geq\ \sum_{\ell \leq L_d}\sum_{i \in \mathcal{M}_d}\frac{y^{\mathrm{LP}}_{jd\ell i}}{p_{jd}}\, \tau^d_\ell + \frac{1}{2}p_{jd} \ \geq\ (1-\alpha)\,t_j^{d,\delta}(\alpha) + \frac{1-\alpha}{2}p_{jd}
    \]
    for every $\alpha\in(0,1)$. The remaining arguments apply verbatim with $t_j^{d,\delta}(\alpha)$ in place of $t_j^d(\alpha)$ and with Constraints~\gref{lp:es:timedependent:machinespeed1} and~\gref{lp:es:timedependent:notbeforerelease}, where we again use that release times are interval endpoints. Hence, both bounds also hold relative to the optimal objective value of~\eqref{lpdelta}. The additional $\epsilon$ in both guarantees again follows from Lemma~\ref{lem:geomlp} and our choice of $\delta$.
\end{proof}

\subsection{Single machine}

Lastly, we show that these approximation factors can be improved for a single machine; we present a more intuitive algorithm which for every day $d$ processes jobs in order of the completion times of an optimal solution to the LP relaxation rather than their $\alpha$-points. Formally, the algorithm proceeds as follows.

\paragraph{Algorithm 3: List scheduling with LP Completion Times.}
\begin{enumerate}
    \item Compute an optimal solution $(y^{\mathrm{LP}},C^{\mathrm{LP}},z^{\mathrm{LP}})$ of~\eqref{lp}.
    \item For each day $d$:
    \begin{enumerate}
        \item Sort jobs in non-decreasing order of $C_{jd}^{\mathrm{LP}}$.
        \item Schedule jobs in this order and start job $j$ at time $\max\{r_{jd},C^{ALG}_{j-1d}\}$ with idle time if necessary.
    \end{enumerate}
\end{enumerate}

This algorithm was previously used by Skutella~\cite{2006SkutellaListSchedAlphaPoints} (see also Hall et al.~\cite{HallSSW97}) for minimizing the sum of weighted completion times and our analysis of this algorithm applies methods (particularly the proof of Lemma~11) described in \cite{2006SkutellaListSchedAlphaPoints}.

\begin{theorem}
\label{thm:single}
    List scheduling in order of LP completion times is a $(2+\epsilon)$-approximation for non-preemptive fair repetitive scheduling in a single machine environment. In the case of non-trivial release times the approximation factor is $3+\epsilon$.
\end{theorem}

The proof derives factors 2 and 3 based on the unit-sized interval formulation (see~\eqref{lp}) and shows that they carry over to~\eqref{lpdelta}, leading to $(2+\epsilon)$ and $(3+\epsilon)$-approximations via Lemma~\ref{lem:geomlp} without and with non-trivial release times respectively.
 In the proof, we naturally upper bound completion times $C^{ALG}_{jd}$ by the sum of processing times of such jobs $k$ for which $C^{\mathrm{LP}}_{kd}\leq C^{\mathrm{LP}}_{jd}$ (plus their latest release time for the case with non-trivial release times), which we in turn upper bound by $2C^{\mathrm{LP}}_{jd}$ (plus an additional $C^{\mathrm{LP}}_{jd}$ term for the case with non-trivial release times). Intuitively, the factor $2$ stems from the fact that the LP has to process the total volume of these jobs on a single machine. Hence, even if it processes them without interruption from time $0$ on, their mean busy time is at least half of their total processing time.

\begin{proof}
    We consider Algorithm~3 for an optimal solution $(y^{\mathrm{LP}},C^{\mathrm{LP}},z^{\mathrm{LP}})$ of~\eqref{lp} and omit the machine index.

    For a given job $j$ and day $d$, denote $K:= \{k\in [n] \mid C_{kd}^{\mathrm{LP}}\leq C_{jd}^{\mathrm{LP}}\}$, and let $p(K) := \sum_{k\in K} p_{kd}$ be the sum of processing times of jobs in $K$. Note that by definition of the algorithm without non-trivial release times it naturally follows that $C^{ALG}_{jd} \leq p(K)$. To show a 2-factor approximation, it therefore suffices to prove that $p(K) \leq 2C_{jd}^{\mathrm{LP}}$.

    By definition of the algorithm and~\eqref{lp:es:timedependent:completiontime}, it follows that
    \begin{align}
        p(K) C_{jd}^{\mathrm{LP}}
            &\geq \sum_{k\in K} p_{kd} C_{kd}^{\mathrm{LP}}\nonumber\\
            & \geq  \sum_{t=0}^{T_d} \left(t + \frac{1}{2}\right) \sum_{k\in K}  y_{kdt}^{\mathrm{LP}}.\label{eq:es:pf2approx:tussenresultaat}
    \end{align}
    We define auxiliary variables $x_t := 1- \sum_{k\in K} y_{kdt}^{\mathrm{LP}}$ to quantify the slack in~\eqref{lp:es:timedependent:machinespeed1}  with respect to $K$. By~\eqref{lp:es:timedependent:processfulljob}, it holds that
    \begin{align*}
        \sum_{t=0}^{p(K)-1} x_t = \sum_{t=p(K)}^{T_d} \sum_{k\in K} y_{kdt}^{\mathrm{LP}} .
    \end{align*}

    We continue from~\eqref{eq:es:pf2approx:tussenresultaat} by using the auxiliary variables.

    \begin{align*}
        p(K) C_{jd}^{\mathrm{LP}}
            &\geq \sum_{t=0}^{p(K)-1} \left(t + \frac{1}{2}\right) \sum_{k\in K}  y_{kdt}^{\mathrm{LP}}  + \left(p(K) + \frac{1}{2}\right) \sum_{t=0}^{p(K)-1} x_{t} \\
            &= \sum_{t=0}^{p(K)-1} \left( \left(t + \frac{1}{2}\right) \sum_{k\in K}  y_{kdt}^{\mathrm{LP}} + p(K)x_{t} + \frac{1}{2}x_{t} \right)\\
            &\geq \sum_{t=0}^{p(K)-1} \left(t + \frac{1}{2}\right)\left( \sum_{k\in K}  y_{kdt}^{\mathrm{LP}} + x_{t} \right) \\
            &= \frac{1}{2}p(K)^2.
    \end{align*}

    Division by $p(K)$ yields the desired factor $2$. We note that $p(K)>0$, as $j\in K$ and all processing times are positive.

    Next, we consider the model with non-trivial release times $r_{jd}$. Again, let $K:= \{k\in [n] \mid C_{kd}^\mathrm{LP}\leq C_{jd}^\mathrm{LP}\}$. By definition of the algorithm, on any day we schedule jobs in increasing order of $C_{jd}^\mathrm{LP}$. Therefore, $\max_{k\in K} r_{kd} + p(K)$ is a natural upper bound for $C^{ALG}_{jd}$. On the other hand, we can bound $C_{jd}^\mathrm{LP}$ from below by $\max_{k\in K} r_{kd}$: by Constraints~\eqref{lp:es:timedependent:completiontime} and~\eqref{lp:es:timedependent:notbeforerelease}, we have $C_{kd}^\mathrm{LP}\geq r_{kd}$ for every job $k$, and $C_{jd}^\mathrm{LP}\geq C_{kd}^\mathrm{LP}$ for all $k\in K$. Using those observations, we can extend the argumentation used for the case without non-trivial release times to derive
    \begin{align*}
        C^{ALG}_{jd}
            &\leq \max_{k\in K} r_{kd} + p(K) \leq C_{jd}^{\mathrm{LP}} + 2 C_{jd}^{\mathrm{LP}}.
    \end{align*}
    This yields a $3$-approximation relative to $\zLP$.

    It remains to argue that these bounds also hold for an optimal solution of~\eqref{lpdelta}. The calculation is the same with the intervals $I^d_\ell$ in place of the unit intervals, and we only point out the differences. First, the right endpoint $\tau^d_\ell$ of an interval is at least its midpoint $\mu_\ell:=\tfrac12(\tau^d_{\ell-1}+\tau^d_\ell)$. Hence, \eqref{eq:es:pf2approx:tussenresultaat} holds with $\mu_\ell$ in place of $t+\tfrac12$. Second, we may assume that $p(K)$ is an interval endpoint: splitting an interval and its allocation proportionally does not change the sum $\sum_{\ell}\mu_\ell\sum_{k\in K}y^{\mathrm{LP}}_{kd\ell}$. Third, the slack is now $x_\ell:=|I^d_\ell|-\sum_{k\in K}y^{\mathrm{LP}}_{kd\ell}$. As before, the total slack of the intervals before $p(K)$ equals the volume that is processed in the intervals after $p(K)$, and the midpoints of the former are at most $p(K)$ while those of the latter are at least $p(K)$. Therefore, the above chain of inequalities gives
    \[
        p(K) C_{jd}^{\mathrm{LP}} \ \geq \sum_{\ell:\,\tau^d_\ell\leq p(K)}\mu_\ell\,|I^d_\ell| \ =\ \frac12 p(K)^2 .
    \]
    The argument for non-trivial release times does not depend on the intervals. Thus, $z^{ALG}\leq 2\,\zLP$ without and $z^{ALG}\leq 3\,\zLP$ with non-trivial release times, as the bounds hold for every job and day. By Lemma~\ref{lem:geomlp} and our choice of $\delta$, this yields the approximation guarantees of $2+\epsilon$ and $3+\epsilon$.
\end{proof}

\subsection{Limits of the time-indexed LP relaxation}
In the following, we want to briefly highlight some technical limitations of the time-indexed LP which clearly distinguish fair repetitive scheduling from minimizing the sum of weighted completion times. For minimizing the sum of weighted completion times, the time-indexed LP has been used to obtain improved approximation guarantees by randomizing the $\alpha$-points~\cite{SchulzS97,2002SchulzSkutellaUnrelatedMachinesRandomizedRounding,2006SkutellaListSchedAlphaPoints}. Unfortunately, such randomization approaches do not transfer to our problem. The key obstacle is the $\max$-function in our objective, which complicates the use of bounds on expected individual completion times in the analysis of randomized algorithms. Moreover, we can show that no deterministic or randomized rounding algorithm can give a better approximation guarantee than $2$ (when comparing to the optimal solution value of the relaxation).

\begin{theorem}\label{thm:int-gap}
The integrality gap of the time-indexed linear programming relaxation~\eqref{lp} for non-preemptive fair repetitive scheduling on a single machine is at least $2$, even for two days, unit weights, no release times and with Constraint~\eqref{eq:lp-ct-ident}.
\end{theorem}

\begin{figure}[t]
\centering
\begin{tikzpicture}[scale=1]
  \begin{scope}
    \node[font=\small,anchor=south] at (1.4,0.85) {\textbf{Integral Schedule}};
    \node[font=\small,anchor=east] at (-0.15,0.25){Day 1};
    \foreach \c/\i in {cgreen/0,cpurple/1,corange/2,cblue/3}{
      \fill[\c] (0.7*\i,0) rectangle (0.7*\i+0.7,0.5);}
    \foreach \x in {0.7,1.4,2.1}{\draw[white,line width=1pt] (\x,0)--(\x,0.5);}
    \draw (0,0) rectangle (2.8,0.5);
    \draw[cbad,very thick,rounded corners=1pt] (2.12,-0.03) rectangle (2.8,0.53);
    \node[font=\small,below,cbad] at (2.6,-0.05){$n^2$};
    \begin{scope}[yshift=-0.3cm]
    \node[font=\small,anchor=east] at (-0.15,-0.85){Day 2};
    \foreach \c/\i in {cblue/0,cgreen/1,cpurple/2,corange/3}{
      \fill[\c] (0.35*\i,-1.1) rectangle (0.35*\i+0.35,-0.6);}
    \foreach \x in {0.35,0.7,1.05}{\draw[white,line width=0.7pt] (\x,-1.1)--(\x,-0.6);}
    \draw (0,-1.1) rectangle (1.4,-0.6);
    \draw[cbad,very thick,rounded corners=1pt] (0,-1.13) rectangle (0.35,-0.57);
    \node[font=\small,below,cbad] at (0.2,-1.15){$1$};
    \node[font=\small,cbad,anchor=north] at (1.4,-1.9)
      {$\OPT(\mathcal{I}_n)\ge n^2+1$};
    \end{scope}
  \end{scope}
  \begin{scope}[shift={(4.2,0)}]
    \node[font=\small,anchor=south] at (1.4,0.85) {\textbf{LP Solution}};
    \node[font=\small,anchor=east] at (-0.15,0.25){Day 1};
    \foreach \t in {0,1,2,3}{
      \fill[cgreen] (0.7*\t,0)     rectangle (0.7*\t+0.7,0.125);
      \fill[cpurple](0.7*\t,0.125) rectangle (0.7*\t+0.7,0.25);
      \fill[corange](0.7*\t,0.25)  rectangle (0.7*\t+0.7,0.375);
      \fill[cblue]  (0.7*\t,0.375) rectangle (0.7*\t+0.7,0.5);
      \draw[white,line width=0.6pt] (0.7*\t,0)--(0.7*\t,0.5);}
    \draw (0,0) rectangle (2.8,0.5);
    \draw[cgood,very thick,densely dashed] (1.75,-0.08)--(1.75,0.58);
    \node[font=\small,cgood,below] at (1.75,-0.08){$n(n+1)/2$};
    \begin{scope}[yshift=-0.3cm]
    \node[font=\small,anchor=east] at (-0.15,-0.85){Day 2};
    \foreach \t in {0,1,2,3}{
      \fill[cgreen] (0.35*\t,-1.1)    rectangle (0.35*\t+0.35,-0.975);
      \fill[cpurple](0.35*\t,-0.975)  rectangle (0.35*\t+0.35,-0.85);
      \fill[corange](0.35*\t,-0.85)   rectangle (0.35*\t+0.35,-0.725);
      \fill[cblue]  (0.35*\t,-0.725)  rectangle (0.35*\t+0.35,-0.6);}
    \draw (0,-1.1) rectangle (1.4,-0.6);
    \draw[cgood,very thick,densely dashed] (0.875,-1.22)--(0.875,-0.52);
    \node[font=\small,cgood,below] at (0.875,-1.22){$(n+1)/2$};
    \node[font=\small,cgood,anchor=north] at (1.4,-1.9)
      {$\zLP(\mathcal{I}_n)\le(n+1)^2/2$};
    \end{scope}
  \end{scope}
\end{tikzpicture}
\caption{A visualization of the integrality gap instance $\mathcal{I}_n$.}
\label{fig:gap}
\end{figure}
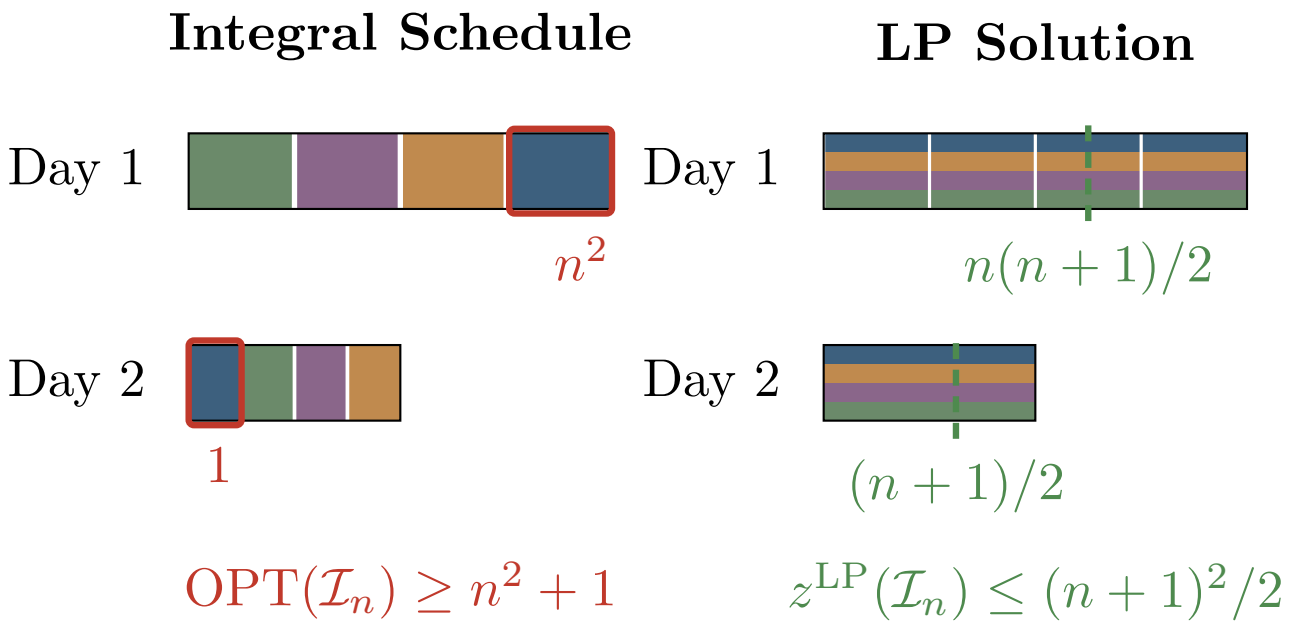

The high-level idea is to consider an instance $\mathcal{I}_n$ with $n$ jobs, where on day~1 every job has processing time $n$ and on day~2 every job has processing time $1$. An integral optimal solution has an objective value of at least $n^2+1$ while there exists a feasible LP solution which uniformly assigns each job to each time slot, satisfies Constraint~\eqref{eq:lp-ct-ident} and has objective value $\frac{(n+1)^2}{2}$. Hence, for any $\delta > 0$, one can choose $n$ large enough such that the integrality gap is at least $2-\delta$. A visualization of the instance can be seen in Figure~\ref{fig:gap}.

\begin{proof}
 We show that for every $\delta > 0$ there is an instance $\mathcal{I}$ of fair repetitive scheduling on a single machine, with unit weights, no release times and $D = 2$ days, such that
		\[
		\frac{\OPT(\mathcal{I})}{\zLP(\mathcal{I})} \;\ge\; 2 - \delta .
		\]

For an integer $n \ge 1$, let $\mathcal{I}_n$ be the instance with job set
$\J = \{1,\dots,n\}$, days $\D = \{1,2\}$, a single machine, unit weights and no release times, where
\[
p_{j1} = n \quad\text{and}\quad p_{j2} = 1 \qquad \text{for all } j \in \J.
\]
The planning horizons
are $T_1+1 = n^2$ and $T_2+1 = n$, and we consider~\eqref{lp} with Constraint~\eqref{eq:lp-ct-ident}.

We first show that $\OPT(\mathcal{I}_n) \ge n^2 + 1$. To this end, observe that any feasible schedule must complete a job at time~$n^2$ or later on day~$1$ and this job cannot complete earlier than time~$1$ on day~$2$. Hence, there exists at least one job $j^\ast$ with cumulative completion time at least $n^2 + 1$ which proves the claim.

Next, we show an upper bound on the optimal objective value of the LP relaxation. In fact, we show that $\zLP(\mathcal{I}_n) \le \tfrac{(n+1)^2}{2}$. To this end, we construct an LP solution where each job receives a $\frac{1}{n}$ fraction of each time slot on both days. More formally,
\[
\hat y_{j1t} = \tfrac1n \ \ (0 \le t \le n^2-1), \qquad
\hat y_{j2t} = \tfrac1n \ \ (0 \le t \le n-1).
\]
This is feasible since each job is fully scheduled on each day and the machine capacity is met with equality for each time slot. Due to Constraint~\eqref{eq:lp-ct-ident}, we get
\[
\hat C_{j1}=\sum_{t=0}^{n^2-1}\frac{1}{n^2}\Big(t+\frac12\Big)+\frac{n}{2}=\frac{n(n+1)}{2}
\qquad\text{and}\qquad
\hat C_{j2}=\sum_{t=0}^{n-1}\frac{1}{n}\Big(t+\frac12\Big)+\frac{1}{2}=\frac{n+1}{2}.
\]
These values also satisfy Constraint~\eqref{lp:es:timedependent:completiontimebound}.
Both values are
independent of $j$, so all jobs have the same cumulative completion time and the solution
		has value
		\[
		\hat z \;=\; \max_{j \in \J} \bigl(\hat C_{j1} + \hat C_{j2}\bigr) \;=\; \frac{(n+1)^2}{2}
		\;\;\ge\;\; \zLP(\mathcal{I}_n).
		\]

		Combining the above gives
		\[
		\frac{\OPT(\mathcal{I}_n)}{\zLP(\mathcal{I}_n)}
		\;\ge\; \frac{2\,(n^2+1)}{(n+1)^2}
		\;\xrightarrow[\;n \to \infty\;]{}\; 2 ,
		\]
		so for every $\delta > 0$ the instance $\mathcal{I}_n$ has ratio at least $2 - \delta$ once
		$n$ is large enough.
\end{proof}

    The above example can also be used to show that the linear programming relaxation based on completion times as variables used by Hermelin et al.~\cite{hermelin2025approximationalgorithmsfairrepetitive} admits an integrality gap of at least $2$. Furthermore, for minimizing weighted completion times, Li~\cite{li2020scheduling} used an alternative time-indexed relaxation in which jobs are assigned starting times rather than multiple time intervals to obtain an approximation algorithm with a guarantee slightly better than $1.5$ even on unrelated machines. Unfortunately, the example underlying Theorem~\ref{thm:int-gap} gives the same integrality gap for this starting-time based time-indexed LP relaxation and, therefore, rules out an improvement via this alternative relaxation.

\section{Extension to polytope scheduling}
\label{sec:psp}

In this section, we show that Theorem~\ref{thm:unr-p} extends to the \emph{polytope scheduling problem (PSP)} introduced by Im et al.~\cite{DBLP:journals/jacm/ImKM18}. In this problem, the scheduler chooses at any point in time a vector of processing rates for the jobs from a packing polytope. PSP is a general abstraction of preemptive scheduling and captures, e.g., preemptive scheduling on unrelated machines, multidimensional scheduling and broadcast scheduling~\cite{DBLP:journals/jacm/ImKM18,JagerLM26,LindermayrLM2026}.

\paragraph{Fair repetitive polytope scheduling.}
As before, we are given a set of days $\mathcal{D}=\{1,\dots,D\}$ and a set of agents $\J=\{1,\dots,n\}$, and every agent $j\in\J$ submits one job on each day $d\in\mathcal{D}$. This job has a processing requirement $p_{jd}>0$, a release time $r_{jd}\geq 0$ and a weight $w_{jd}\geq 0$. Instead of a machine environment, we are given a packing polytope
\[
\mathcal{P}_d=\{y\in\mathbb{R}^n_{\geq 0}\mid B_d\, y\leq \mathbf{1}\}
\]
for each day $d$, where $B_d$ is a matrix with non-negative rational entries and without zero columns. A schedule for day $d$ specifies for every point in time $t\geq 0$ a rate vector $y_d(t)=(y_{jd}(t))_{j\in\J}\in\mathcal{P}_d$ such that $y_{jd}(t)=0$ for all $t<r_{jd}$. The completion time $C_{jd}$ of the job of agent $j$ on day $d$ is the earliest point in time $t'$ with $\int_0^{t'}y_{jd}(t)\,dt\geq p_{jd}$. As before, the objective is to minimize the maximum cumulative weighted completion time $\max_{j\in\J}\sum_{d\in\mathcal{D}}w_{jd}C_{jd}$. We refer to this problem as \emph{fair repetitive polytope scheduling}.

We use two simple properties of packing polytopes. First, $\mathcal{P}_d$ is downward-closed, i.e., $y\in\mathcal{P}_d$ and $0\leq y'\leq y$ imply $y'\in\mathcal{P}_d$. Second, the maximum rate at which the job of agent $j$ can be processed on day $d$ is $\rho_{jd}:=\max\{y_j\mid y\in\mathcal{P}_d\}=1/\max_k (B_d)_{kj}$, which is positive and finite. Hence, every schedule needs at least $\pi_{jd}:=p_{jd}/\rho_{jd}$ time units to process this job, and we have $C_{jd}\geq r_{jd}+\pi_{jd}$. Let $\pi_{\min}:=\min_{j,d}\pi_{jd}$.

\begin{theorem}
\label{thm:psp}
For any $\epsilon>0$, there is a $(4+\epsilon)$-approximation algorithm for fair repetitive polytope scheduling with release times.
\end{theorem}

We follow the approach of Section~\ref{sec:approxtimeind}. Since the processing rates of a job are not bounded by $1$, the midpoint bound of the unit-sized interval formulation is not valid in general. Therefore, we directly work with a geometric LP and the corresponding $\alpha$-points. Our algorithm is the slow-motion algorithm of J\"ager et al.~\cite{JagerLM26} for polytope scheduling with the objective of minimizing the sum of weighted completion times (see also~\cite{LindermayrLM2026,QueyranneS02}), where we fix $\alpha$ instead of choosing it at random.

\paragraph{The LP.}
We first bound the planning horizon. To this end, let $R_d:=\max_{j\in\J}r_{jd}$ and consider the schedule that, on every day $d$, starts at time $R_d$ and processes the jobs one after another, each at its maximum rate. This schedule is feasible, completes all jobs of day $d$ by time $R_d+\sum_{j\in\J}\pi_{jd}$ and thus has an objective value of at most
\[
U:=\max_{j\in\J}\sum_{d\in\mathcal{D}}w_{jd}\Big(R_d+\sum_{k\in\J}\pi_{kd}\Big).
\]
For each day $d$, let $S_d:=\max\{R_d,U/w^{\min}_d\}$, where $w^{\min}_d$ is the smallest positive weight of a job on day $d$, and $S_d:=R_d$ if all jobs of day $d$ have weight zero. We define the planning horizon of day $d$ as $H_d:=S_d+\sum_{j\in\J}\pi_{jd}$.

\begin{lemma}
\label{lem:psp-horizon}
For every schedule with objective value $z\leq U$, there is a schedule with objective value at most $z$ in which all jobs of day $d$ complete by time $H_d$, for every day $d\in\mathcal{D}$.
\end{lemma}
\begin{proof}
Consider a schedule with objective value $z\leq U$ and fix a day $d$. Every job with positive weight satisfies $w_{jd}C_{jd}\leq z\leq U$ and thus completes by time $U/w^{\min}_d\leq S_d$. We modify the schedule for the jobs with weight zero on day $d$. To this end, we set their rates to zero before time $S_d$, which maintains feasibility since $\mathcal{P}_d$ is downward-closed and does not change the completion time of any other job. From time $S_d$ on, all jobs are released and all jobs with positive weight are completed. Hence, we can process the jobs with weight zero one after another, each at its maximum rate, such that they complete by time $H_d$. Since these jobs have weight zero, the objective value does not increase.
\end{proof}

Let $\delta\in(0,\tfrac12]$. As in Section~\ref{sec:lp}, we discretize the time horizon of each day $d$ into intervals $I^d_\ell=[\tau^d_{\ell-1},\tau^d_\ell)$ for $\ell=1,\dots,L_d$, whose endpoints are the points $0$ and $H_d$, the points $\delta \pi_{\min}(1+\delta)^q$ for $q=0,1,2,\dots$ that are smaller than $H_d$, and all release times of day $d$. Let $x_{jd\ell}$ be the decision variable denoting the amount of processing that the job of agent $j$ receives in the interval $I^d_\ell$ on day $d$, and let $x_{d\ell}:=(x_{jd\ell})_{j\in\J}$. We consider the following linear program:
\begin{align}
    \min \ \  &  z,   \tag{LP$^{\mathrm{PSP}}_\delta$} \label{lppsp}  \\
     \text{s.t.}\ \ &
    z \geq \sum_{d\in\mathcal{D}} w_{jd} C_{jd}, &&  {\forall j \in \J} \label{psp:obj}
    \\
    & \sum_{\ell\leq L_d} x_{jd\ell} = p_{jd}, &&    {\forall j \in\J, d\in \mathcal{D}} \label{psp:full}
    \\
    & B_d\, x_{d\ell} \leq |I^d_\ell|\cdot\mathbf{1} , && {\forall d \in \mathcal{D}, \ell \leq L_d} \label{psp:polytope}
    \\
    & C_{jd} \geq \sum_{\ell\leq L_d} \frac{x_{jd\ell}}{p_{jd}}\, \tau^d_\ell, && {\forall j \in \J, d\in \mathcal{D}} \label{psp:ct}
    \\
    & x_{jd\ell} \geq 0, &&   \forall j \in\J, d\in \mathcal{D}, \ell \leq L_d \label{psp:nonneg}
    \\
    & x_{jd\ell} = 0, &&  \forall j \in\J, d\in \mathcal{D}, \ell \leq L_d \text{ with } \tau^d_{\ell} \leq r_{jd} \label{psp:release}
\end{align}
Constraint~\eqref{psp:polytope} states that the average rate vector $x_{d\ell}/|I^d_\ell|$ of an interval is contained in $\mathcal{P}_d$. The remaining constraints are the counterparts of the constraints of~\eqref{lpdelta}.

\begin{lemma}
\label{lem:psp-lp}
Let $\delta\in(0,\tfrac12]$. The number of variables and constraints of~\eqref{lppsp} is polynomial in the input size and $1/\delta$, and its optimal objective value satisfies $\zLP \leq (1+2\delta)\,\OPT$, where $\OPT$ is the optimal objective value of fair repetitive polytope scheduling.
\end{lemma}
\begin{proof}
As in the proof of Lemma~\ref{lem:geomlp}, we have $L_d\leq n+3+\frac{2}{\delta}\ln\big(\frac{H_d}{\delta \pi_{\min}}\big)$, which is polynomial in the input size and $1/\delta$ since the encoding length of $H_d$ is polynomial in the input size. Moreover, for every day $d$, every interval $I^d_\ell$ and every point in time $t\in I^d_\ell$, we again have $\tau^d_\ell\leq(1+\delta)\,t+\delta \pi_{\min}$.

Consider a schedule with rates $y_{jd}(t)$, completion times $C^\sigma_{jd}$ and objective value $z^\sigma\leq U$. By Lemma~\ref{lem:psp-horizon}, we may assume that all jobs of day $d$ complete by time $H_d$. Moreover, we may assume that $y_{jd}(t)=0$ for all $t\geq C^\sigma_{jd}$, as $\mathcal{P}_d$ is downward-closed. Let $x_{jd\ell}:=\int_{I^d_\ell}y_{jd}(t)\,dt$. We show that $x$ together with $C_{jd}:=(1+2\delta)C^\sigma_{jd}$ and $z:=(1+2\delta)z^\sigma$ is a feasible solution to~\eqref{lppsp}. Constraint~\eqref{psp:full} holds as every job receives exactly its processing requirement. Constraint~\eqref{psp:polytope} holds since
\[
B_d\,x_{d\ell}=\int_{I^d_\ell}B_d\,y_d(t)\,dt\leq |I^d_\ell|\cdot\mathbf{1}.
\]
Constraint~\eqref{psp:release} holds since the release times are interval endpoints and no job is processed before its release time. It remains to consider Constraint~\eqref{psp:ct}. To this end, consider an interval $I^d_\ell$ with $x_{jd\ell}>0$. Then, the job is processed at some point in time $t\in I^d_\ell$ with $t<C^\sigma_{jd}$. Since $\pi_{\min}\leq \pi_{jd}\leq C^\sigma_{jd}$, we obtain $\tau^d_\ell\leq(1+\delta)\,C^\sigma_{jd}+\delta \pi_{\min}\leq(1+2\delta)\,C^\sigma_{jd}$. With Constraint~\eqref{psp:full}, this implies
\[
\sum_{\ell\leq L_d}\frac{x_{jd\ell}}{p_{jd}}\,\tau^d_\ell\ \leq\ (1+2\delta)\,C^\sigma_{jd}\ =\ C_{jd}.
\]
Hence, $\zLP\leq(1+2\delta)\,z^\sigma$. Since there are schedules with objective value at most $U$, the claim follows.
\end{proof}

\paragraph{The algorithm.}
For a solution $(x^{\mathrm{LP}},C^{\mathrm{LP}},z^{\mathrm{LP}})$ of~\eqref{lppsp} and $\alpha\in(0,1)$, we define the $\alpha$-point of job $j$ on day $d$ as in Section~\ref{sec:lp}, i.e., as the right endpoint of the first interval at the end of which an $\alpha$-fraction of the job has been processed:
\[
t_j^{d,\delta}(\alpha) := \min_{\ell=1,\dots,L_d}\left\{\tau^d_\ell \;\middle|\;  \sum_{\ell' \leq \ell} \frac{x^{\mathrm{LP}}_{jd\ell'}}{p_{jd}} \geq \alpha \right\}.
\]

\paragraph{Algorithm 4: Slow-Motion for polytope scheduling.}
\begin{enumerate}
    \item Compute an optimal solution $(x^{\mathrm{LP}},C^{\mathrm{LP}},z^{\mathrm{LP}})$ of~\eqref{lppsp}.
    \item Fix an $\alpha \in (0,1)$ and compute the $\alpha$-points.
    \item For all days $d$ and intervals $I^d_\ell$, consider the stretched interval $[\frac{\tau^d_{\ell-1}}{\alpha}, \frac{\tau^d_\ell}{\alpha})$. In this interval, process every job $j$ with $\tau^d_\ell\leq t_j^{d,\delta}(\alpha)$ at the constant rate $x^{\mathrm{LP}}_{jd\ell}/|I^d_\ell|$ until it is completed. All other jobs are not processed in this interval.
\end{enumerate}

\begin{proof}[Proof of Theorem~\ref{thm:psp}]
Let $\delta:=\min\{\tfrac12,\tfrac{\epsilon}{12}\}$. We show that Algorithm~4 with $\alpha=1/2$ computes a feasible schedule with objective value $z^{ALG}\leq 4\,\zLP$. To this end, fix an arbitrary $\alpha\in(0,1)$, a day $d$ and a job $j$.

We first argue that the schedule is feasible. In the stretched interval of $I^d_\ell$, the rate of every job is at most $x^{\mathrm{LP}}_{jd\ell}/|I^d_\ell|$. By Constraint~\eqref{psp:polytope}, the vector $x^{\mathrm{LP}}_{d\ell}/|I^d_\ell|$ is contained in $\mathcal{P}_d$. Since $\mathcal{P}_d$ is downward-closed, the rate vector of the algorithm is contained in $\mathcal{P}_d$ at any point in time. Moreover, by Constraint~\eqref{psp:release} and since release times are interval endpoints, job $j$ is only processed in the stretched intervals of intervals $I^d_\ell$ with $\tau^d_{\ell-1}\geq r_{jd}$, which start at time $\tau^d_{\ell-1}/\alpha\geq r_{jd}$.

Next, we bound the completion time $C^{ALG}_{jd}$ of job $j$. The stretched interval of $I^d_\ell$ has length $|I^d_\ell|/\alpha$. Hence, if $\tau^d_\ell\leq t_j^{d,\delta}(\alpha)$ and the job is not completed earlier, it receives an amount of $x^{\mathrm{LP}}_{jd\ell}/\alpha$ of processing in this interval. By definition of the $\alpha$-points, we have
\[
\frac{1}{\alpha}\sum_{\ell:\,\tau^d_\ell\leq t_j^{d,\delta}(\alpha)}x^{\mathrm{LP}}_{jd\ell}\ \geq\ p_{jd}.
\]
Thus, job $j$ is completed at the latest at the end of the stretched interval of the interval that ends at its $\alpha$-point, i.e., $C^{ALG}_{jd}\leq \frac{1}{\alpha}\,t_j^{d,\delta}(\alpha)$. On the other hand, at least a $(1-\alpha)$-fraction of job $j$ is processed in intervals with $\tau^d_\ell\geq t_j^{d,\delta}(\alpha)$ in the LP solution. As in the proof of Theorem~\ref{thm:unr-p}, Constraint~\eqref{psp:ct} therefore implies
\[
C^{\mathrm{LP}}_{jd}\ \geq\ \sum_{\ell\leq L_d}\frac{x^{\mathrm{LP}}_{jd\ell}}{p_{jd}}\,\tau^d_\ell\ \geq\ (1-\alpha)\,t_j^{d,\delta}(\alpha).
\]
Combining both bounds yields $C^{ALG}_{jd}\leq\frac{1}{\alpha(1-\alpha)}C^{\mathrm{LP}}_{jd}$ for every job and day. For $\alpha=1/2$, we obtain
\[
z^{ALG}=\max_{j\in\J}\sum_{d\in\mathcal{D}}w_{jd}C^{ALG}_{jd}\ \leq\ \max_{j\in\J}\sum_{d\in\mathcal{D}}4\,w_{jd}C^{\mathrm{LP}}_{jd}\ \leq\ 4\,\zLP,
\]
where the last inequality follows from Constraint~\eqref{psp:obj}. By Lemma~\ref{lem:psp-lp} and our choice of $\delta$, we conclude $z^{ALG}\leq4(1+2\delta)\,\OPT\leq(4+\epsilon)\,\OPT$. The algorithm runs in polynomial time, and the rate vector of the computed schedule is piecewise constant: on each day~$d$, it only changes at the endpoints of the stretched intervals and at the completion times of the jobs, i.e., at most $L_d+n$ times.
\end{proof}

We conclude this section with a remark on the relation to Theorem~\ref{thm:unr-p}. Preemptive scheduling on unrelated machines is a special case of polytope scheduling~\cite{DBLP:journals/jacm/ImKM18,JagerLM26}: we view the job of agent $j$ on day $d$ as one unit of work, i.e., $p_{jd}:=1$, which machine $i$ processes at speed $1/p_{jdi}$. Then, the feasible rate vectors of day $d$ are the vectors $y$ with $y_j=\sum_{i\in\mathcal{M}_d}\lambda_{ji}/p_{jdi}$, where $\lambda_{ji}\geq 0$ is the fraction of time that machine $i$ spends on job $j$, with $\sum_{j\in\J}\lambda_{ji}\leq 1$ for every machine $i$ and $\sum_{i\in\mathcal{M}_d}\lambda_{ji}\leq 1$ for every job $j$. The above arguments also apply if $\mathcal{P}_d$ is given by such a formulation with additional variables, as they only use that $\mathcal{P}_d$ is a bounded, downward-closed polytope over which we can optimize via linear programming. Note that a rate vector of this polytope may process a job on several machines at the same time. As in the proof of Theorem~\ref{thm:unr-p}, the allocation of a stretched interval can be turned into a preemptive schedule on the machines within the same interval via open shop scheduling~\cite{gonzalez1976open}. In this sense, Theorem~\ref{thm:psp} generalizes Theorem~\ref{thm:unr-p}.

\section{Discussion of results and open questions}
\label{sec:discussion}

We studied fair repetitive scheduling with the objective of minimizing the maximum cumulative (weighted) completion time over all agents and presented the first approximation algorithms for general machine environments. Moreover, we showed that Theorem~\ref{thm:unr-p} extends to the more general {\em polytope scheduling problem}, a general abstraction of preemptive scheduling problems via packing polytopes that has received quite some attention recently~\cite{DBLP:journals/jacm/ImKM18,JagerLM26} (Theorem~\ref{thm:psp}). We leave it to future work to improve these approximation results by exploring techniques beyond those based on LP relaxations.

\paragraph{Lower bounds and tightness.} It is not clear whether our approximation factors are close to being tight, and it is important to distinguish limitations of the problem itself from limitations of the LP.

Regarding the problem itself, the only known lower bound is due to Hermelin et al.~\cite{2025HermelinFairnessinRepetitiveScheduling}, who rule out approximation factors below $38/37$ for the general problem on a single machine, unless P=NP. This bound also applies to our general multi-machine models, which include that case. Preemption does not avoid this bound: on a single machine without release times, scheduling the jobs non-preemptively in the order of their completion times in a preemptive schedule does not increase any completion time.

Regarding the LP, Theorem~\ref{thm:int-gap} shows that the time-indexed relaxation~\eqref{lp} for non-preemptive scheduling has an integrality gap of at least $2$, even with two days, unit weights, no release times and Constraint~\eqref{eq:lp-ct-ident}. This rules out a guarantee with a fixed factor below $2$ relative to $\zLP$. Therefore, the factor $2$ in the proof of Theorem~\ref{thm:single} is tight for this LP. A better approximation relative to $\OPT$ may still be possible. Indeed, the gap instances are agent-invariant, and our approximation scheme (Theorem~\ref{thm:jobinvptas-unr}) applies to them when the agents are listed explicitly.

None of these bounds shows that our guarantees of $3+\epsilon$, $4+\epsilon$ and $3+2\sqrt{2}+\epsilon$ are tight, and closing these gaps remains open. Our LP treats each day through its own scheduling polytope and links the days only via Constraint~\eqref{lp:es:timedependent:minsumofcompl}. It is an interesting question whether a relaxation with stronger constraints across days can help to determine whether the gap between the lower bound of $2$ and our factors for identical and unrelated machines is intrinsic.

\paragraph{Further open questions.} Is the agent-invariant setting, for which we give a PTAS (for polynomially bounded~$n$), strongly NP-hard, ruling out a fully polynomial-time approximation scheme (FPTAS)? Hermelin et al.~\cite{hermelin2025approximationalgorithmsfairrepetitive} gave a QPTAS for the day-invariant setting which leaves open how to obtain a PTAS.

\paragraph{Fairness measures.} An intriguing question when considering fairness is always whether or not one is considering the right measure. Our measure may punish small jobs, delaying them behind large ones to balance cumulative completion times. Moreover, as completion times include the time before a job is released, our measure can favor jobs that are released late.

A natural alternative is the cumulative \emph{flow time} $\sum_{d}w_{jd}F_{jd}$ with $F_{jd}=C_{jd}-r_{jd}$. Our analysis is based on bounds of the form $C^{ALG}_{jd}\leq\rho\, C^{\mathrm{LP}}_{jd}$ for every job and day. With $F^{\mathrm{LP}}_{jd}:=C^{\mathrm{LP}}_{jd}-r_{jd}$, these bounds only imply
\[
F^{ALG}_{jd}\ \leq\ \rho\, F^{\mathrm{LP}}_{jd}+(\rho-1)\,r_{jd}.
\]
Thus, subtracting release times does not in general preserve the approximation guarantee. When all release times are zero, completion time and flow time coincide and our results apply. We leave the approximability of cumulative flow time with non-trivial release times for future research.

A second alternative is the cumulative \emph{normalized completion time} $C_{jd}/p_{jd}$, to which our weighted results extend by setting $w_{jd}=1/p_{jd}$, for positive and machine-independent processing times. This is to be distinguished from the \emph{stretch} $(C_{jd}-r_{jd})/p_{jd}$, which normalizes the flow time and is therefore not covered if there are non-trivial release times. A third alternative is the cumulative starting time, which is more challenging: our techniques yield only additive terms depending on individual processing times, and obtaining clean multiplicative guarantees remains open.

\section*{Acknowledgements}
Leoni Winschermann has received funding from the European Union's Horizon Europe research and innovation programme under grant agreement no.\ 101160665 -- AHEAD project.

\bibliographystyle{alpha}
\bibliography{fullversion}

\end{document}